\ifdefined\pdfminorversion\pdfminorversion=7\relax\fi
\documentclass[10pt,a4paper]{article}
\usepackage[T1]{fontenc}
\usepackage[a4paper,textwidth=156mm,textheight=244mm,centering]{geometry}
\usepackage{amsmath,amssymb,booktabs,array,graphicx}
\usepackage{newtxtext,newtxmath}
\usepackage{bm}
\usepackage[section]{placeins}
\usepackage[authoryear,round]{natbib}
\bibpunct{(}{)}{;}{a}{}{,}
\usepackage[font=small,labelfont=bf,labelsep=period]{caption}
\usepackage[hidelinks,bookmarksnumbered=true,pdfpagelabels=false]{hyperref}
\numberwithin{equation}{section}
\hypersetup{hidelinks,bookmarksnumbered=true,
  pdftitle={Wave-particle turbulence simulation (WPTS): a conservative kinetic paradigm for near-wall turbulence on under-resolved meshes},
  pdfauthor={Gaocheng Liu, Xiaojian Yang and Kun Xu}}
\newcommand{\dd}{\mathrm{d}}

\newcommand{\gF}{\bm{\mathcal F}}
\begin{document}
\raggedbottom
\begin{center}
{\LARGE\bfseries Wave--particle turbulence simulation (WPTS):\\[3pt]
a conservative kinetic paradigm for near-wall\\[3pt]
turbulence on under-resolved meshes\par}
\vspace{1.2em}
{\large Gaocheng Liu$^{1}$, Xiaojian Yang$^{1}$ and Kun Xu$^{1,2,3}$\par}
\vspace{.65em}
\small
$^1$Department of Mathematics, Hong Kong University of Science and Technology,\\
Clear Water Bay, Kowloon, Hong Kong, China\\
$^2$Department of Mechanical and Aerospace Engineering, Hong Kong University of\\
Science and Technology, Clear Water Bay, Kowloon, Hong Kong, China\\
$^3$Shenzhen Research Institute, Hong Kong University of Science and Technology, Shenzhen, China\\[4pt]
Corresponding author: Kun Xu, \href{mailto:makxu@ust.hk}{makxu@ust.hk}
\end{center}

\begin{abstract}
Wall turbulence is difficult to predict on meshes that resolve the viscous sublayer but are coarse in the spanwise direction: implicit large-eddy simulation (iLES) and eddy-viscosity models under-predict the cross-stream momentum transport, while grid-scale streaks retain excessive tangential energy. To address this, we extend wave--particle turbulence simulation (WPTS) to such flows without a wall model, with discrete fluid particles representing unresolved transport and a continuous wave component describing grid-resolved motion through a gas-kinetic scheme (GKS). Near a wall, particle velocities are sampled from an anisotropic distribution set by the spanwise resolution deficit, wall distance and mean shear. In the under-resolved near-wall layer, the grid-scale spanwise motion of the wave component is damped at a rate proportional to the mean shear, and the covariance of the sampled velocities is adjusted to account for the reduction in resolved stress and kinetic energy. The method conserves mass, momentum and energy and reduces to GKS when the spanwise mesh resolves the near-wall structures. Channel flow at $Re_\tau\approx180$ and plane Couette flow at $Re_w=1500$ are computed with one set of model constants, calibrated for these flows, on meshes whose spanwise spacing is about half the near-wall streak spacing. WPTS gives wall tractions within $2\%$ of direct numerical simulation and Reynolds-stress errors of $6$--$11\%$, against $10$--$39\%$ for iLES on the same solver and wall tractions about $20\%$ low for a WALE model. In the buffer layer the particles represent about two-thirds of the wall-normal variance and half of the Reynolds shear stress.
\end{abstract}

\section{Introduction}\label{sec:introduction}
Wall-bounded turbulence remains difficult to predict on coarse computational meshes because the turbulent motions responsible for wall-normal momentum transport are both small and highly anisotropic. The fidelity with which these motions are represented determines both the skin friction and the distribution of the Reynolds stresses. Wall-resolved large-eddy simulation resolves the viscous wall layer directly, but its computational cost remains high even when only the larger turbulent motions are to be captured \citep{ChoiMoin2012,Jimenez2018}. In practical computations, a mesh often places the first wall-normal grid point inside the viscous sublayer while using substantially coarser streamwise and spanwise spacings. Resolving the wall-normal distance, however, does not guarantee that the velocity fluctuations governing turbulent transport are represented.

In the near-wall region these fluctuations are organised by an autonomous regeneration cycle of alternating low- and high-speed streaks flanked by quasi-streamwise vortices, whose cross-stream motions redistribute mean momentum \citep{Hamilton1995,JimenezPinelli1999}. The streaks have a mean spanwise spacing of approximately $100$ wall units \citep{Kline1967,SmithMetzler1983}, and the cycle sustains itself only in domains spanning at least this width \citep{JimenezMoin1991}. Farther from the wall the characteristic length scales grow, and kinetic energy is distributed differently among the velocity components \citep{Kim1987,Pope2000,Jimenez2012}. Consequently, the part of the velocity distribution that a fixed mesh cannot capture changes in both magnitude and anisotropy across the boundary layer.

Grid-resolution studies of wall-resolved LES reflect this structure. In wall-resolved LES, typical streamwise and spanwise grid spacings are $50$--$150$ and $15$--$40$ wall units, respectively \citep{Georgiadis2009}. On coarser grids, the skin friction and the individual Reynolds stresses respond differently to the directional grid spacings; in particular, the wall friction and the wall-normal fluctuations are most sensitive to the spanwise spacing \citep{Rezaeiravesh2018}. Grid anisotropy alters the resolved statistics even in homogeneous isotropic turbulence \citep{Haering2019}. When the spanwise spacing approaches half the streak spacing, the grid poorly resolves the quasi-streamwise vortices. The cross-stream transport and the Reynolds shear stress are then suppressed, while the surviving streaky motion is represented only at the grid scale and retains excess kinetic energy in the tangential components (see \S\ref{sec:results}). A uniform increase or decrease of dissipation acts on all components in the same direction and therefore cannot correct both effects.

Standard LES closures account for the influence of unresolved motions through additional subgrid-scale (SGS) stresses. Eddy-viscosity models, including the dynamic, WALE and Vreman formulations, have proved effective across many turbulent flows \citep{Germano1991,Lilly1992,Nicoud1999,Vreman2004}, and structural and mixed models provide other approximations to the unresolved stress tensor \citep{Clark1979,Sarghini1999}. In implicit LES (iLES), the corresponding transfer is supplied by the truncation error of the discretisation \citep{Ghosal1996,KravchenkoMoin1997,Pope2004}. An eddy-viscosity stress responds to the local resolved strain rate. When the resolved cross-stream motions are weak, the modelled stress may be too small to compensate for the loss of wall-normal momentum transport.

Kinetic theory provides an alternative route to turbulence modelling. Extended Boltzmann and BGK-type descriptions represent turbulent transport as a relaxation process with a turbulence-dependent time scale \citep{Chen2003,Chen2023Kinetic,Xin2026,Cao2025}, and Fokker--Planck formalisms have been used to construct turbulence closures \citep{Luan2025}. Lagrangian probability density function (PDF) methods track stochastic fluid particles whose velocities represent the turbulent stresses \citep{Pope1994,HaworthPope1986}. Within the gas-kinetic framework, the multiscale gas-kinetic scheme (MS-GKS) combines RANS- and LES-scale information in an extended BGK evolution \citep{Tan2016MSGKS,Tan2018Multiscale}. A common insight of these approaches is that turbulent transport is non-equilibrium transport: its magnitude and character depend on how far a fluid parcel travels before relaxing towards the local equilibrium state, compared with the scale at which the flow is observed. Recent gas-kinetic work makes this observation scale explicit, recovering the Boltzmann and Navier--Stokes descriptions as its limits \citep{Guo2026Unified} and decomposing the distribution function into wave and particle components according to the local evolution time scale \citep{LiuXu2026WPD}.

Wave--particle turbulence simulation (WPTS), introduced by \citet{Yang2026WPTS}, was developed for turbulent flows on under-resolved grids and builds on the unified gas-kinetic wave--particle (UGKWP) method \citep{Liu2020UGKWP,Zhu2019} and the unified gas-kinetic scheme \citep{XuHuang2010}. In WPTS the fluid distribution function is decomposed according to the local mesh resolution: a continuous wave component evolves the grid-resolved motion with a gas-kinetic scheme (GKS) \citep{Xu2001}, while discrete fluid particles represent the unresolved scales through non-equilibrium free transport and finite relaxation. The equilibrium distribution is defined with a total temperature that includes the unresolved fluctuation energy, so that equilibrium corresponds to the complete conversion of unresolved fluctuations into internal energy. The exchanges between the two components conserve mass, momentum and energy. Where the mesh resolves the flow, WPTS reduces to GKS; where it does not, the particle mass fraction increases. WPTS has been applied to compressible mixing layers \citep{Yang2026WPTS}, spatially developing round jets \citep{Yang2025Jet,Yang2026Mixing}, and flat-plate boundary-layer transition with an equilibrium wall model \citep{Yang2026Equations}. However, the evolution of particles in an under-resolved near-wall layer without a wall model remains an open question, which is the focus of the present work.

In the present study, WPTS is extended to wall-bounded turbulence on anisotropic grids that resolve the wall-normal viscous sublayer but are too coarse in the spanwise direction to capture the near-wall cycle of streaks and quasi-streamwise vortices. Near the wall, the unresolved velocity fluctuations are strongly anisotropic. The mean particle lifetime is only about two time steps, leaving little time for the mean shear to generate a correlation between streamwise and wall-normal velocities. This correlation is therefore prescribed at sampling (\S\ref{sec:shearphysics}). The sampling distribution depends on the local spanwise resolution deficit, the wall distance and the mean shear. The coarse mesh also leaves excess energy in the resolved spanwise fluctuations near the wall. Damping these fluctuations at a rate proportional to the mean shear converts kinetic energy into internal energy, consistent with the WPTS definition of total temperature. The sampled velocity distribution accounts for the resulting changes in the resolved stresses and kinetic energy. The particles are coupled to a high-order GKS wave solver through a centred estimate of particle transport across cell faces. This estimate reduces sampling noise while preserving the conservative update. When the spanwise mesh resolves the near-wall structures, particle generation and damping cease and the scheme recovers the GKS used for iLES in the absence of particles.

The method is assessed in pressure-driven channel flow ($Re_\tau\approx180$) and plane Couette flow ($Re_w=1500$) without a wall model. The total shear stress varies linearly across the channel but is uniform across the Couette gap \citep{Bech1995,LeeMoser2018}, so the two flows test the same closure, with the same constants, under different shear distributions. In both configurations the mesh places the first cell centre within one viscous unit of the wall, while the streamwise and spanwise spacings are about $95$ and $48$ wall units. Wall friction and Reynolds stresses are compared with DNS \citep{LeeMoser2015,LeeMoser2018} and with iLES and WALE calculations using the same GKS solver. For WPTS, the stresses are also separated into resolved and particle contributions.

Section~\ref{sec:framework} reviews the kinetic model of WPTS. Section~\ref{sec:algorithm} describes the physical modelling and computational algorithm of WPTS following \citet{Yang2026WPTS} and \citet{Yang2026Equations}. Section~\ref{sec:closure} relates the shear stress carried by short-lived particles to their velocity distribution and presents the near-wall closure. Sections~\ref{sec:results}--\ref{sec:conclusions} give the results, discussion and conclusions.

\section{Kinetic model of wave\texorpdfstring{--}{\unichar{8211}}particle turbulence simulation}\label{sec:framework}
WPTS starts from the BGK model of gas-kinetic theory,
\begin{equation}
 \frac{\partial f}{\partial t}+\bm u\boldsymbol\cdot\nabla_{\bm x}f=\frac{g-f}{\tau_\mu},\label{eq:bgk}
\end{equation}
where $f(\bm x,t,\bm u,\bm\zeta)$ is the gas distribution function in terms of the velocity $\bm u$ and the internal variables $\bm\zeta$, $g$ is the Maxwellian distribution corresponding to the local macroscopic state and $\tau_\mu=\mu/p$ is the molecular relaxation time. The conservative variables $\bm W=(\rho,\rho\bm U,\mathcal E)^{\mathsf T}$ are the moments $\bm W=\int\bm\psi f\,\dd\Xi$, with $\bm\psi=(1,\bm u,(|\bm u|^2+|\bm\zeta|^2)/2)^{\mathsf T}$ and $\dd\Xi=\dd\bm u\,\dd\bm\zeta$. The compatibility condition $\int\bm\psi(g-f)\,\dd\Xi=0$ gives the conservation of mass, momentum and total energy. The internal energy and pressure of a state $\bm W$ are $I(\bm W)=\mathcal E-\rho|\bm U|^2/2$ and $p_W=(\gamma-1)I(\bm W)$, with $\gamma=1.4$.

On a mesh that resolves the relevant flow structures, $f$ evolves according to (\ref{eq:bgk}). When the mesh cannot resolve all these structures, WPTS decomposes the distribution function into a wave component and a particle component \citep{Yang2026Equations},
\begin{equation}
 f=f_w+f_p.\label{eq:distributionpartition}
\end{equation}
The wave component $f_w$ represents the grid-resolved motion and is evolved as a continuous field. The particle component $f_p$ describes motion on scales unresolved by the mesh. In WPTS each particle represents a discrete fluid element. The decomposition depends on the local mesh resolution. With $\mathcal{D}=\partial_t+\bm u\boldsymbol\cdot\nabla_{\bm x}$, the two components obey the model equations of \citet{Yang2026Equations},
\begin{align}
 \mathcal{D}f_w+\bm a_w\boldsymbol\cdot\nabla_{\bm u}f_w
 &=\frac{g-f}{\tau_\mu}+\frac{f_p}{\tau_n}-\mathcal S_{\mathrm{gen}},\label{eq:wavekinetic}\\
 \mathcal{D}f_p+\bm a_p\boldsymbol\cdot\nabla_{\bm u}f_p
 &=-\frac{f_p}{\tau_n}+\mathcal S_{\mathrm{gen}},\qquad
 \tau_n=\tau_\mu+\tau_t.\label{eq:particlekinetic}
\end{align}
Here $\mathcal S_{\mathrm{gen}}$ describes particle generation from the wave component, $f_p/\tau_n$ describes the return of particles to the wave component, and the turbulent relaxation time $\tau_t$ enters the particle lifetime distribution. The accelerations $\bm a_p$ and $\bm a_w$ satisfy $\bm a_w\boldsymbol\cdot\nabla_{\bm u}f_w=-\bm a_p\boldsymbol\cdot\nabla_{\bm u}f_p$, so the two components exchange momentum and energy while conserving their totals. Adding (\ref{eq:wavekinetic}) and (\ref{eq:particlekinetic}) cancels the exchange terms and recovers (\ref{eq:bgk}). An imposed external drive is accounted for separately.

In the discrete representation of $f_p$, a particle $p$ carries a mass $m_p$, a velocity $\bm v_p$ and a stored specific energy $e_p$. Its specific total energy consists of the kinetic energy associated with $\bm v_p$ and the internal energy $e_p$. The vector $\bm\phi_p$ of conserved quantities carried by the particle and the wave--particle decomposition in cell $i$ are given by
\begin{equation}
 \bm\phi_p=m_p\big(1,\bm v_p,e_p+\tfrac{1}{2}|\bm v_p|^2\big)^{\mathsf T},\qquad
 \bm P_i=\frac{1}{V_i}\sum_{p\in i}\bm\phi_p,\qquad
 \bm W_i=\bm H_i+\bm P_i,\label{eq:partition}
\end{equation}
where $V_i$ is the volume of cell $i$, $\bm P_i$ the particle component and $\bm H_i$ the wave component of the cell-averaged state. The total energy in $\bm W$ includes both the kinetic and the stored energy of the particles. The internal energy of the cell-averaged state thus includes the kinetic energy of unresolved velocity fluctuations. The corresponding total temperature determines the pressure $p_W$ and the Maxwellian $g$ in WPTS.

Section~\ref{sec:algorithm} describes the physical modelling of the two components in (\ref{eq:wavekinetic}) and (\ref{eq:particlekinetic}), including wave evolution (\S\ref{sec:waveflux}) and particle generation, migration and return to the wave component (\S\ref{sec:particlestep}).

\section{Physical modelling and numerical algorithm of WPTS}\label{sec:algorithm}
Let $\bm W_i^n$ denote the cell-averaged conservative variables at time $t^n$ in a control volume $\Omega_i$ of volume $V_i$. The finite-volume update from $t^n$ to $t^{n+1}=t^n+\Delta t$ combines the wave fluxes across the cell faces with the transport of mass, momentum and energy by the particles.

The subscripts O and N distinguish the existing particles at $t^n$ from those newly sampled during the time step. The wave state before sampling is $\bm H_O=\bm W^n-\bm P_O$, where $\bm P_O$ gives the mass, momentum and total energy of the existing particles per unit volume, as in (\ref{eq:partition}). Section~\ref{sec:closure} specifies the model parameters that determine the target particle mass fraction $\chi$, the velocity covariance $\bm\Sigma$, the distribution of particle lifetimes $L_b$ and the near-wall relaxation rate $\omega_r$.

\subsection{Time evolution and flux decomposition}\label{sec:fluxsplit}
Let $t$ denote the time elapsed since the start of a step and $f_0$ the distribution at $t=0$. Along a characteristic, the integral solution of the BGK equation (\ref{eq:bgk}) is
\begin{equation}
 f(\bm x,t,\bm u,\bm\zeta)=\frac{1}{\tau_\mu}\int_0^tg\big(\bm x-\bm u(t-t'),t',\bm u,\bm\zeta\big)\,e^{-(t-t')/\tau_\mu}\,\dd t'
 +e^{-t/\tau_\mu}f_0(\bm x-\bm ut,\bm u,\bm\zeta).
 \label{eq:integralsolution}
\end{equation}
The first term integrates the local Maxwellian $g$ along the characteristic at earlier times $t'$. The second describes free transport of $f_0$ from $\bm x-\bm u t$ to $\bm x$. In GKS both terms are evaluated from the reconstructed flow field \citep{Xu2001}. In WPTS, free transport has both wave and particle contributions. The wave flux uses the weights $1-e^{-t/\tau_n}$ and $e^{-t/\tau_n}$ for equilibrium and free transport, respectively, with $\tau_n=\tau_\mu+\tau_t$. The first-order Chapman--Enskog terms retain $\tau_\mu$ as shown in equation~(\ref{eq:appendixwaveweights}) of Appendix~\ref{app:wavecoeff}.

The finite-volume update in WPTS \citep{Yang2025Jet,Yang2026WPTS} takes the form
\begingroup
\begin{equation}
 \bm W_i^{n+1}=\bm W_i^n-\frac{1}{V_i}\sum_{f\in\partial\Omega_i}A_f
 \left[\gF_f^{\mathrm{eq}}(\Delta t)+\gF_f^{\mathrm{fr,wave}}(\Delta t)\right]
 +\frac{\bm w_i^{\mathrm{fr,part}}(\Delta t)}{V_i}, \label{eq:macroupdate}
\end{equation}
\endgroup
where $A_f$ is the area of face $f$ on the boundary $\partial\Omega_i$, with the normal pointing out of cell $i$. The equilibrium flux $\gF_f^{\mathrm{eq}}$ and the free-transport flux $\gF_f^{\mathrm{fr,wave}}$ of the wave component are time integrals per unit area. The particle contribution $\bm w_i^{\mathrm{fr,part}}$ is the net transfer of mass, momentum and energy into the cell by the existing particles over $\Delta t$. In particular, their wall-normal motion transports streamwise momentum between layers. The wave flux accounts for the transport of newly sampled particles during their first step.

\subsection{Wave evolution}\label{sec:waveflux}
At each stage of the two-stage fourth-order GKS \citep{LiDu2016,Pan2016}, the wave flux $\gF_f^{\mathrm{wave}}=\gF_f^{\mathrm{eq}}+\gF_f^{\mathrm{fr,wave}}$ is evaluated over intervals of length $\eta=\Delta t/2$ and $\Delta t$. Fitting a flux linear in time to the two integrals gives the flux and its time derivative at the start of the stage (equation~(\ref{eq:appendixfluxfit}) in Appendix~\ref{app:twostage}).
\begin{enumerate}
 \item \emph{Reconstruction.} The total conservative field $\bm W$ is reconstructed at each face with the WENO-AO scheme \citep{Balsara2016,JiangShu1996,JiXu2020}. The reconstructed increment is scaled by the local wave mass fraction and limited to keep the wave state admissible, as in equation~(\ref{eq:appendixbackgroundmap}).
 \item \emph{Evolution.} With the face index omitted, the time-integrated wave flux is
 \begingroup\medmuskip=2mu\thickmuskip=3mu \begin{equation}
  \gF^{\mathrm{wave}}(\eta)=\gF^{\mathrm{GKS}}(\eta)
        +J_n(\bm F_H-\bm F_W)+\gF^{\mathrm{int}},\qquad
  J_n=\int_0^\eta e^{-t/\tau_n}\,\dd t=\tau_n(1-e^{-\eta/\tau_n}).\label{eq:waveflux}
 \end{equation}\endgroup
 The first term, $\gF^{\mathrm{GKS}}$, is the time-integrated GKS flux of the total state \citep{Xu2001}. The Maxwellian flux moments $\bm F_W$ and $\bm F_H$ are evaluated from the total and wave interface states, respectively. Appendix~\ref{app:wavecoeff} gives the moments in equation~(\ref{eq:appendixgksmoments}) and the integrated GKS flux in equation~(\ref{eq:appendixwavecancellation}). The integral $J_n$ weights free transport by the survival probability $e^{-t/\tau_n}$. The second term replaces $J_n\bm F_W$ by $J_n\bm F_H$ to account for the separate transport of the existing particles. The gradient terms still use the total state.

 The last term, $\gF^{\mathrm{int}}$, accounts for the pressure traction and pressure work associated with the stored specific energy $e_p$ of the existing particles. The corresponding cell pressure is $(\gamma-1)V_i^{-1}\sum_{p\in O_i}m_pe_p$, where $O_i$ contains the existing particles in cell $i$ at the stage under consideration. Appendix~\ref{app:wavecoeff} gives the face moments and their time weights.
 \item \emph{Projection.} Projecting all surviving particles onto their host cells gives $\bm P_i^{n+1}$ by (\ref{eq:partition}). The updated wave state is $\bm H_i^{n+1}=\bm W_i^{n+1}-\bm P_i^{n+1}$ \citep{Yang2026WPTS}.
\end{enumerate}
In the absence of particles, $\bm H_O=\bm W$, $\bm w_i^{\mathrm{fr,part}}=0$ and $\gF^{\mathrm{int}}=0$, so that
\begingroup
\begin{equation}
 \bm P=0\quad\Longrightarrow\quad
 \gF^{\mathrm{wave}}(\eta)=\gF^{\mathrm{GKS}}(\eta).\label{eq:gkslimit}
\end{equation}
\endgroup
With the same reconstruction, wall conditions and time integration, this is the high-order iLES used for comparison in \S\ref{sec:results}.

\subsection{Particle evolution}\label{sec:particlestep}
Particles evolve through generation, migration and annihilation. The binary collisions of \citet{Yang2026Equations} are omitted here.
\begin{enumerate}
 \item \emph{Generation.} In a cell of volume $V$, let $M=\rho V$ be the total mass, $M_O$ the mass of the existing particles and $M_H=M-M_O$ the wave mass. The mass required to reach the target fraction $\chi$, subject to the available wave mass, is
 \begin{equation}
  M_c=\min\{M_H,(\chi M-M_O)_+\},\label{eq:birthmass}
 \end{equation}
 where $(a)_+=\max(a,0)$. For $M_c>0$, particles of equal mass $m_p=\chi M/K_p$ are sampled in pairs, with a nominal count of $K_p=32$ particles per cell at the target mass fraction. Stochastic rounding gives an integer pair count with mean $M_c/(2m_p)$. The sampled mass $M_N$ is $2m_p$ times this count.

 The wave state $\bm H_O=(\rho_H,\bm H_m,\mathcal E_H)^{\mathsf T}$ gives the mass, momentum and total energy densities. Its mean velocity is $\bm U_H=\bm H_m/\rho_H$. The indices $x$, $y$ and $z$ denote the streamwise, wall-normal and spanwise directions. Three independent standard normal variables $Z_x$, $Z_y$ and $Z_z$ generate a perturbation $\bm c$ with covariance $\bm\Sigma$ and a pair of velocities $\bm v^\pm$,
 \begin{equation}
  \begin{aligned}
  c_y&=\sqrt{\Sigma_{yy}}\,Z_y,\qquad
  c_x=\frac{\Sigma_{xy}}{\Sigma_{yy}}c_y
        +\sqrt{\Sigma_{xx}-\frac{\Sigma_{xy}^2}{\Sigma_{yy}}}\,Z_x,\qquad
  c_z=\sqrt{\Sigma_{zz}}\,Z_z,\\
  \bm v^\pm&=\bm U_H\pm\bm c .
  \end{aligned}\label{eq:birthcomponents}
 \end{equation}
 The covariance entries $\Sigma_{ij}$ are specified in \S\ref{sec:sampling} and adjusted for near-wall relaxation in \S\ref{sec:transfer}. The diagonal entries set the variances, and the term proportional to $c_y$ in $c_x$ sets $\Sigma_{xy}$. The opposite fluctuations cancel in the momentum of each pair, whereas their products add in the shear stress.

 For $M_N>0$, the stored specific energy of each newly sampled particle is
 \begin{equation}
  e_p=\frac{I(\bm H_O)}{\rho_H}
  -\frac{1}{2M_N}\sum_{p\in N}m_p|\bm v_p-\bm U_H|^2 .
  \label{eq:birthenergy}
 \end{equation}
 Here $I(\bm H_O)/\rho_H$ is the specific internal energy of the wave state. The sum accounts for the fluctuation kinetic energy of the new particles $N$. The pair symmetry and (\ref{eq:birthenergy}) give $\sum_{p\in N}\bm\phi_p=(M_N/\rho_H)\bm H_O$, so sampling conserves mass, momentum and energy. Generation is admissible only if $e_p\geq0$ and the remaining wave state is physical. Initial particle positions are sampled uniformly within the cell. The remaining lifetime $L_p^{\mathrm{rem}}$ is initialised to $L_b$ from (\ref{eq:times}).
 \item \emph{Migration.} Over an interval of length $\eta$ from $t^n$, a particle moves freely for $\ell_p=\min(L_p^{\mathrm{rem}},\eta)$. Its position $\bm x_p$ and velocity $\bm v_p$ satisfy
 \begin{equation}
  \dot{\bm x}_p=\bm v_p,\qquad
  \dot{\bm v}_p=\bm a_p=-\frac{\nabla p_W}{\rho},\label{eq:trajectory}
 \end{equation}
 where the acceleration $\bm a_p$ is evaluated from the pressure $p_W$ and density $\rho$ of the total state at $t^n$ and held constant. For a flight without reflection, the increments in velocity and position are $\bm a_p\ell_p$ and $\bm v_p^n\ell_p+\tfrac12\bm a_p\ell_p^2$, respectively. Specular reflection reverses the wall-normal velocity at impact. Pressure work changes the particle kinetic energy, with the corresponding change in wave energy given by (\ref{eq:partition}).
 \item \emph{Annihilation.} A particle whose lifetime expires returns its mass, momentum and energy $\bm\phi_p$ to the wave component in its final cell. Surviving particles carry their updated positions, velocities and remaining lifetimes $L_p^{\mathrm{rem}}-\Delta t$ into the next step.
\end{enumerate}

\subsection{Particle transport across cell faces}\label{sec:particleflux}
Earlier WPTS calculations summed the conserved quantities carried by particles crossing each face \citep{Yang2025Jet,Yang2026WPTS}. With few particles per cell, the number of crossings fluctuates appreciably from step to step. Here the transfer across an interior face is estimated from the particle moments and displacements on both sides.

Let $\bm Q_f(\eta)$ be the signed transfer of mass, momentum and energy across face $f$ over $[t^n,t^n+\eta]$, with the normal directed from cell $L$ to cell $R$. If either cell contains particles at $t^n$, the $k$th component of $\bm Q_f$ is given by the centred estimate
\begin{equation}
 Q_f^{k,\mathrm{c}}(\eta)=\frac{A_f}{2}\left[
 \frac{1}{V_L}\sum_{p\in L}\phi_p^k\delta_{p,n}
 +\frac{1}{V_R}\sum_{p\in R}\phi_p^k\delta_{p,n}\right],\qquad
 \delta_{p,n}=v_{p,n}\ell_p+\tfrac{1}{2}a_{p,n}\ell_p^2 ,
 \label{eq:centredparticleflux}
\end{equation}
where $V_L$ and $V_R$ are the cell volumes. Each sum uses the particles in that cell at $t^n$, with $\phi_p^k$ the $k$th component of the initial particle moment vector in (\ref{eq:partition}). The initial velocity $v_{p,n}$, acceleration $a_{p,n}$ and signed displacement $\delta_{p,n}$ are taken along the face normal.

For a face parallel to the wall, the streamwise momentum transfer in (\ref{eq:centredparticleflux}) depends on the product $m_p v_{p,x}\delta_{p,n}$ of streamwise momentum and wall-normal displacement. If neither cell contains particles at $t^n$, $\bm Q_f$ is obtained from actual crossings by existing particles arriving from other cells.

On a uniform mesh, for small monotone displacements, (\ref{eq:centredparticleflux}) gives the expected transfer for positions uniformly distributed over the two adjacent cells. Distributing each particle over its host cell alone gives a first-order diffusive term that is absent from the centred estimate (equation~(\ref{eq:upwindcentred}) in Appendix~\ref{app:flux}). The choice of spatial distribution can therefore change the mean transfer near a wall as well as the sampling noise. Particle--mesh PDF methods also distinguish the evolution of particles from the estimation of grid quantities \citep{XuPope1999,Muradoglu2001}.

\subsection{Macroscopic update}\label{sec:integration}
The particle contribution to (\ref{eq:macroupdate}) is the sum of the signed face transfers and the wall impulse,
\begingroup
\begin{equation}
 \bm w_i^{\mathrm{fr,part}}(\eta)=
 \sum_{f:\,R=i}\bm Q_f(\eta)-\sum_{f:\,L=i}\bm Q_f(\eta)
 +\bm I_i^{\mathrm{wall}}(\eta),
 \label{eq:particlebalance}
\end{equation}
\endgroup
where each interior face contributes $+\bm Q_f$ to the right cell and $-\bm Q_f$ to the left. The momentum entries of $\bm I_i^{\mathrm{wall}}$ give the impulse on existing particles reflected at the wall. Its mass and energy entries are zero. The half- and full-step transfers use the same trajectories.

 Equation (\ref{eq:macroupdate}) combines the wave flux from both stages with the full-step particle transfer. Equations~(\ref{eq:appendixhalfstep}) and~(\ref{eq:appendixfullstep}) in Appendix~\ref{app:twostage} give the two updates. In the channel, the uniform driving impulse that keeps the bulk velocity constant is then applied to the total momentum, the total energy and the particle velocities. The cell balance uses the face transfers, whereas $\bm P_i^{n+1}$ uses the actual particle positions. The difference enters the wave component through (\ref{eq:partition}). The near-wall relaxation of \S\ref{sec:nearwall}, applied after this update, conserves mass and energy in every cell and momentum in every plane.

\subsection{Time-stepping procedure for WPTS}\label{sec:stepsummary}

\begin{enumerate}
 \item \emph{Statistics.} Project the existing particles onto the mesh to obtain $\bm P_O$ and hence $\bm H_O$. When the closure is due for an update, evaluate $\chi$, $\bm\Sigma$ and $\omega_r$ from the running plane statistics (\S\ref{sec:closureorder}).
 \item \emph{Generation.} Sample particle pairs from $\bm H_O$ using (\ref{eq:birthmass})--(\ref{eq:birthenergy}) and draw their lifetimes from (\ref{eq:times}).
 \item \emph{Migration and annihilation.} Advance the particles with (\ref{eq:trajectory}), apply wall reflections and return particles whose lifetimes have expired to the wave component.
 \item \emph{Particle transport.} Accumulate $\bm w_i^{\mathrm{fr,part}}$ for the half and full steps with (\ref{eq:particlebalance}).
 \item \emph{Wave flux.} Reconstruct the face states and evaluate (\ref{eq:waveflux}) at each stage.
 \item \emph{Update.} Combine the wave and particle contributions in (\ref{eq:macroupdate}), apply the driving impulse when present and recover the wave component.
 \item \emph{Near-wall relaxation.} Apply (\ref{eq:discreterelaxation}) to the spanwise fluctuations and update the running plane statistics.
\end{enumerate}

\section{Closure for under-resolved wall turbulence}\label{sec:closure}
The near-wall closure uses plane averages of the resolved flow variables and the plane-averaged momentum balance. The wall-normal coordinate $Y$ is measured from the centreplane, and $d$ is the distance to the nearest wall. Wall variables in the closure use a nominal friction velocity $u_{\tau,0}=Re_{\tau,0}\nu/h$, so that $d^+=du_{\tau,0}/\nu$ and $\Delta_z^+=\Delta_zu_{\tau,0}/\nu$, where $\Delta_z$ is the spanwise grid spacing. For the channel, $Re_{\tau,0}=180$ is the nominal Reynolds number of the flow. For plane Couette flow, no value follows a priori from $Re_w$, and $Re_{\tau,0}=93$ is taken from the DNS at the same $Re_w$ \citep{LeeMoser2018}. The nominal friction velocity sets the wall scales for the closure. The shear target uses the running mean wall stress (\S\ref{sec:sampling}). The figures use the DNS friction velocity $u_{\tau,D}$. One set of constants, listed in table~\ref{tab:closureparameters}, is used for both flows.

\subsection{Reynolds shear-stress budget from the particle kinetic equation}\label{sec:shearphysics}
The transport equation for the second moment of the particle distribution shows how particle generation and mean shear each contribute to the Reynolds shear stress. Consider a locally uniform mean shear $\overline{\bm U}=(\overline U(Y),0,0)$ with $S=\partial_Y\overline U$. Let $\bm c=\bm v_p-\overline{\bm U}$, $C_{ij}^p=\langle c_ic_j\rangle_p$ and $R_{ij}^{p,\ell}=\alpha_pC_{ij}^p$, where $\langle\cdot\rangle_p$ denotes particle-mass weighting, $\alpha_p=\rho_p/\rho$ is the particle mass fraction, $\rho_p$ the particle mass per unit volume, and $\ell$ marks a local estimate. Multiplying (\ref{eq:particlekinetic}) by $c_xc_y$ and integrating gives, for locally constant density,
\begin{equation}
 \frac{DR_{xy}^{p,\ell}}{Dt}
 =G_{xy}-\frac{R_{xy}^{p,\ell}}{\tau_n}
       -SR_{yy}^{p,\ell}+\mathcal A_{xy}+\mathcal T_{xy}.
 \label{eq:shearmoment}
\end{equation}
The generation moment $G_{xy}=\rho^{-1}\int c_xc_y\mathcal S_{\mathrm{gen}}\,\dd\Xi$ accounts for the correlation in the sampled velocities. The return term removes the contribution of particles that merge into the wave component. The term $-SR_{yy}^{p,\ell}$ is the mean-shear production: a particle moving between layers keeps a streamwise velocity that differs from the mean at its new position. $\mathcal A_{xy}$ collects the acceleration correlations and $\mathcal T_{xy}$ the transport of the third moment. Equation (\ref{eq:shearmoment}) provides the shear-stress budget for the closure analysis. The numerical scheme advances the particles directly.

The same mechanism can be seen from a single particle. For frozen shear, negligible acceleration correlations and constant wall-normal velocity, $\dot c_x=-Sc_y$ and $\dot c_y=0$, so a particle of age $t$ has $c_xc_y=c_{x,b}c_y-Stc_y^2$, where the subscript $b$ denotes the value at the time of sampling. If the particle age is independent of the initial velocity, a stationary population has
\begin{equation}
 \begin{aligned}
 C_{xy}^p&\simeq C_{xy,b}^p-T_RSC_{yy}^p,\\
 \widehat\tau_p=-\alpha_pC_{xy}^p
 &\simeq-\alpha_pC_{xy,b}^p+\alpha_pC_{yy}^pT_RS,
 \end{aligned}\label{eq:particleshearinterpretation}
\end{equation}
where $T_R$ is the mean age of the surviving particles and $\rho\widehat\tau_p$ is the shear stress they carry. In (\ref{eq:particleshearinterpretation}), the first contribution to $\widehat\tau_p$ comes from the initial velocity covariance $C_{xy,b}^p$ and the second from the mean shear acting over the mean particle age $T_R$. Both are proportional to the particle mass fraction $\alpha_p$.

Isotropic sampling gives zero correlation between the streamwise and wall-normal velocity fluctuations. The reflection $c_y\mapsto-c_y$ leaves a distribution $\mathcal P_b(\bm c)=F(|\bm c|^2)$ unchanged but reverses $c_xc_y$, so that
\begin{equation}
 \mathbb E_b[c_xc_y]=\int c_xc_yF(|\bm c|^2)\,\dd\bm c
 =-\mathbb E_b[c_xc_y]=0.\label{eq:isotropicbirth}
\end{equation}
Independent zero-mean components have the same property even with unequal variances, so the velocity components must be correlated at sampling to give a non-zero initial shear stress. Shear stress can also develop during particle transport as a particle moves relative to the background velocity $\bm U_{\mathrm{bg}}$: with $\bm c=\bm v_p-\bm U_{\mathrm{bg}}(\bm x_p,t)$,
\begin{equation}
 \frac{\dd c_i}{\dd t}=b_i-c_k\partial_kU_{\mathrm{bg},i},\qquad
 b_i=a_{p,i}-(\partial_t+U_{\mathrm{bg},k}\partial_k)U_{\mathrm{bg},i},
 \label{eq:relativeparticleacceleration}
\end{equation}
where the gradient term is the mean-shear production of (\ref{eq:shearmoment}) and needs time to act. The mean particle lifetime in the present closure is only a few time steps (\S\ref{sec:times}). The time step is about $0.005$ in wall units in the present calculations, so $T_RS$ is of order $10^{-2}$ for a mean shear of order unity in wall units, and little anisotropy develops along a trajectory. Over this short time, the anisotropy of the unresolved motion must therefore be specified in the sampled velocity distribution. The resulting anisotropy enters the estimate of particle transport in (\ref{eq:centredparticleflux}).

\subsection{Relaxation time and particle lifetime in WPTS}\label{sec:times}
In previous WPTS applications to free shear flows and to wall-modelled transition \citep{Yang2026WPTS,Yang2026Mixing,Yang2026Equations}, the unresolved fluctuations are treated as locally isotropic, and a relaxation time $\tau_t$ obtained from a Smagorinsky or mixing-length viscosity sets both the particle mass fraction and the free-transport time. For the wall flows considered here, the mass fraction and the anisotropy are prescribed separately in \S\ref{sec:mass} and \S\ref{sec:sampling}. The turbulent relaxation time $\tau_t$ is set equal to the time step. The discrete scheme assigns each particle a lifetime $L_b$ at birth,
\begin{equation}
 \tau_t=\Delta t,\qquad
 \tau_n=\tau_\mu+\tau_t,\qquad
 L_b=\Delta t-\tau_{n,b}\ln\xi.\label{eq:times}
\end{equation}
Here $\tau_{n,b}$ is the value of $\tau_n$ in the cell at birth and $\xi$ is a dimensionless random number drawn once from the uniform distribution on $(0,1)$. Each new particle survives the first step, during which the wave flux accounts for its transport. The remaining lifetime $-\tau_{n,b}\ln\xi$ is exponentially distributed with mean $\tau_{n,b}$. During this interval the particle contributes explicitly to the particle flux. For $\tau_\mu\approx0.1\Delta t$, the mean lifetime is $\Delta t+\tau_{n,b}\approx2.1\Delta t$. For the shear production term in (\ref{eq:particleshearinterpretation}), continuous sampling gives a mean particle age $T_R\approx1.3\Delta t$ (equation~(\ref{eq:appendixshiftedage}) in Appendix~\ref{app:popweights}).

\subsection{Determination of the particle mass fraction from grid resolution}\label{sec:mass}
The particles represent the part of the near-wall motion that the spanwise mesh cannot resolve. The extent of this unresolved motion depends on how much the spanwise spacing exceeds the wall-resolved limit and on the size of the local energy-containing eddies. Following the wall-resolved LES criteria \citep{PiomelliBalaras2002,ChoiMoin2012}, a spanwise spacing $\Delta_0^+=15$ is taken as resolving the near-wall structures, and the resolution deficit is measured by the excess spacing $\Delta_e^+=(\Delta_z^+-\Delta_0^+)_+$. Near the wall, the size of the energy-containing eddies combines a near-wall eddy length $\ell_v^+$ with a linear growth in wall distance, $\ell_e^+=\ell_v^++b_vd^+$ \citep{Pope2000,Jimenez2012}. The ratio of the unresolved to the resolved wall-normal stress is expressed as a function of the excess spacing relative to the eddy size,
\begin{equation}
 g_r=\left(\frac{\Delta_e^+}{\ell_v^++b_vd^+}\right)^{p_v},\qquad
 \chi=\min\left(\frac{g_r}{1+g_r},\,\chi_{\max}\right).
 \label{eq:resolutiondeficit}
\end{equation}
The weight $g_r$ increases as the mesh becomes coarse compared with the local eddies, is larger near the wall than in the core for the same spacing, and vanishes when $\Delta_z^+\le\Delta_0^+$. Its coefficients describe the resolution deficit of the underlying scheme (\S\ref{sec:constants}). If the ratio of particle to resolved wall-normal stress is $g_r$, the fraction of the total wall-normal stress carried by particles is $g_r/(1+g_r)$. This fraction sets the target particle mass fraction $\chi$ in (\ref{eq:birthmass}), subject to the cap $\chi_{\max}$.

The sampling rule uses the target mass fraction $\chi$. The stationary estimate of the particle mass fraction at the end of a step is denoted by $\bar\alpha$, and the actual mass fraction in the simulation by $\alpha_p$. For the stationary estimate, the survival probability of an existing particle over one step is $q=\exp(-\Delta t/\tau_{n,\mathrm{ref}})$, with $\tau_{n,\mathrm{ref}}$ evaluated at the reference viscosity and pressure. Balancing survival and replenishment to $\chi$ as in Appendix~\ref{app:popweights} gives
\begin{equation}
 \bar\alpha=\frac{\chi}{2-q},\qquad
 \bar\alpha_O=\bar\alpha\,\frac{\tau_{n,\mathrm{ref}}}{\Delta t}(1-q),
 \label{eq:populationweights}
\end{equation}
where $\bar\alpha_O$ is the step-averaged mass fraction of the existing particles that contribute explicitly to the particle flux. At the upper bound $\chi_{\max}=0.2$, the present time steps give $q\approx0.40$. Equation (\ref{eq:populationweights}) then predicts a stationary mean particle mass fraction $\bar\alpha\approx0.125$ and a step-averaged fraction $\bar\alpha_O\approx0.082$ for the existing particles. The bound on $\chi$ is active near the wall ($d_D^+\lesssim65$), where $g_r/(1+g_r)>\chi_{\max}$. For a given target wall-normal stress, the variance per unit particle mass varies inversely with $\bar\alpha$ (\S\ref{sec:sampling}).

\subsection{Anisotropic velocity distribution of newly sampled particles}\label{sec:sampling}
Near a wall the unresolved velocity distribution is strongly anisotropic: wall-normal motion carries momentum across the mean gradient, and its correlation with the streamwise velocity is the Reynolds shear stress. Earlier WPTS calculations sample the particle velocities isotropically about the local mean with a prescribed unresolved kinetic energy \citep{Yang2026WPTS,Yang2026Equations}; by (\ref{eq:isotropicbirth}), the initial shear stress is then zero. In the present method, particle velocities are sampled from an anisotropic Gaussian distribution. Spanwise reflection symmetry allows a streamwise--wall-normal correlation and excludes correlations with the spanwise velocity, so the covariance has the form
\begin{equation}
 \bm\Sigma=\begin{pmatrix}
 \Sigma_{xx}&\Sigma_{xy}&0\\
 \Sigma_{xy}&\Sigma_{yy}&0\\
 0&0&\Sigma_{zz}
 \end{pmatrix}.
 \label{eq:birthcovariance}
\end{equation}
Two prescribed stresses and two constraints on the velocity variances determine the covariance matrix. The expressions below apply before the near-wall adjustment in \S\ref{sec:nearwall}--\ref{sec:transfer}, which raises the targets in the layer adjacent to the wall.

\emph{Wall-normal stress target.} The unresolved wall-normal stress is modelled as a fraction of the resolved wall-normal stress,
\begin{equation}
 \bar\alpha\Sigma_{yy}=\max(g_r,g_{\min})\,R_{yy}^{\mathrm{res}},
 \label{eq:vvtarget}
\end{equation}
where $R_{yy}^{\mathrm{res}}$ is the resolved wall-normal stress defined in equation~(\ref{eq:appendixreconstructedstress}) of Appendix~\ref{app:statistics}. Dividing the right-hand side of (\ref{eq:vvtarget}) by $\bar\alpha$ gives the variance per unit particle mass. The lower bound $g_{\min}$ represents the part of the outer-layer wall-normal motion that remains unresolved on this family of meshes, where $g_r$ becomes small (\S\ref{sec:constants}).

\emph{Shear-stress target.} The total shear stress follows from the plane-averaged streamwise momentum balance: $\tau_{\mathrm{tot}}=-\tau_wY/h$ in the channel and $\tau_{\mathrm{tot}}=\tau_w$ in Couette flow, where $\tau_w$ is the running mean wall stress of the calculation, obtained from the driving impulse in the channel and from the wall traction in Couette flow. The particles carry the fraction $s$ of this flux. Only the existing particles contribute explicitly to the momentum flux across cell faces, so the target uses their mass fraction $\bar\alpha_O$:
\begin{equation}
 \bar\rho\,\bar\alpha_O\Sigma_{xy}=-s\tau_{\mathrm{tot}},
 \label{eq:sheartarget}
\end{equation}
where $\bar\rho$ is the plane-mean density. The expression for $s$ combines three factors,
\begin{equation}
 \begin{gathered}
 s=\min\left(s_0\phi_s,\,\frac{C_s\bar\rho g_rR_{yy}^{\mathrm{res}}}{|\tau_{\mathrm{tot}}|}\right),\qquad
 \phi_s=\min\left(1,\frac{\kappa d|S|}{u_{\tau,0}}\right),\\
 s_0=c_s\Delta_e^+\big(1-e^{-d^+/A^+}\big)^3,\qquad
 A^+=a_s\left(\frac{24}{\Delta_z^+}\right)^{1/2},
 \end{gathered}
 \label{eq:shearshare}
\end{equation}
with $S=\partial_Y\widetilde U$ the plane-averaged mean shear. The unresolved fraction $s_0$ grows with the excess spacing $\Delta_e^+$ and vanishes as the mesh approaches the wall-resolved limit. Its cubic, van Driest-type wall damping \citep{vanDriest1956,Pope2000} follows the $O(d^{+3})$ behaviour of the Reynolds shear stress at a no-slip wall, and its damping thickness $A^+$ decreases slowly as the spanwise spacing increases, so that on a coarser mesh the unresolved shear extends closer to the wall. The factor $\phi_s$ scales the local mean shear by the logarithmic-layer shear $u_{\tau,0}/(\kappa d)$ and is bounded above by unity. It vanishes at the wall and approaches unity in the buffer layer. Towards the centreplane, $\phi_s$ decreases to zero in the channel, whereas the mean shear remains finite in Couette flow. The second argument of the minimum in (\ref{eq:shearshare}) limits the initial shear-stress target where the resolved wall-normal variance is small. The prescribed coefficient is $C_s=10$. For comparison, the DNS ratio $|R_{xy}|/R_{yy}$ is about 10 at $d_D^+\approx1.5$ in channel flow and $d_D^+\approx0.9$ in Couette flow \citep{LeeMoser2015,LeeMoser2018}. The limit applies before the covariance adjustments in \S\ref{sec:transfer}. The fraction $s$ is set to zero where $\tau_{\mathrm{tot}}$ vanishes.

\emph{Realisability and spanwise blocking.} Near a wall the streamwise velocity fluctuations are much larger than the wall-normal ones \citep{Kim1987,Pope2000}. The streamwise variance is taken as the smallest value compatible with the prescribed shear for a correlation coefficient bounded by $r_c$,
\begin{equation}
 \Sigma_{xx}=\max\left(\Sigma_{yy},\frac{\Sigma_{xy}^2}{r_c^2\Sigma_{yy}}\right),\qquad
 \Sigma_{zz}=\Sigma_{yy}\big[1-e^{-(d/\Delta_z)^2}\big].
 \label{eq:birthshape}
\end{equation}
With $r_c=0.9<1$ the covariance is positive definite. Near the wall the bound is active and sets $\Sigma_{xx}$. Spanwise particle motion is reduced within about one spanwise spacing of the wall, where the resolved field already carries excess spanwise energy (\S\ref{sec:nearwall}), and approaches the wall-normal variance farther from the wall. The main contributions of the particles near the wall are thus to the wall-normal variance and the Reynolds shear stress, both poorly resolved on the coarse mesh.

\subsection{Near-wall damping of resolved spanwise velocity fluctuations}\label{sec:nearwall}
On the present meshes, the spanwise grid spacing $\Delta_z^+$ is about half the mean spacing of the near-wall streaks, $\lambda_z^+\approx100$ \citep{Kline1967,SmithMetzler1983}. With only two cells per streak spacing, the mesh poorly resolves the quasi-streamwise vortices associated with the near-wall cycle \citep{Hamilton1995,JimenezMoin1991}. The effect differs between velocity components. The resolved field lacks wall-normal variance yet carries excess spanwise variance $R_{zz}^{\mathrm{res}}$ within about one spanwise grid spacing of the wall (\S\ref{sec:roles}).

Reducing the spanwise variance of newly sampled particles in (\ref{eq:birthshape}) limits their contribution to the total spanwise variance, but leaves the excess in the resolved field. We therefore damp the resolved spanwise fluctuation in this layer. In the WPTS energy partition \citep{Yang2026Equations}, the kinetic energy removed by damping becomes internal energy. Section~\ref{sec:transfer} describes how the resulting changes in stress and energy enter the velocity covariance of newly sampled particles.

Let $w'=U_z-\widetilde U_z$, where $U_z$ is the spanwise velocity obtained from the total cell state $\bm W$ and $\widetilde U_z$ is its instantaneous density-weighted mean over the wall-parallel plane. The fluctuation $w'$ relaxes towards zero at a rate $\omega_r$ proportional to the magnitude of the mean streamwise shear $S$,
\begin{equation}
 \begin{gathered}
 \left.\frac{\partial w'}{\partial t}\right|_{\mathrm{rel}}=-\omega_r\,w',\qquad
 \omega_r=C_r\,\Delta_e^+\,f_d(d)\,|S|,\\
 f_d=\big[1-e^{-(d^+/\ell_v^+)^2}\big]\,e^{-(d/\Delta_z)^2}.
 \end{gathered}
 \label{eq:relaxation}
\end{equation}
Linear damping of this form is the counterpart of the linear forcing used to sustain or control turbulence \citep{Lundgren2003,deLaageDeMeux2015}. The mean shear $|S|$ sets the inverse time scale. The same excess spacing $\Delta_e^+$ that sets the target particle mass fraction in (\ref{eq:resolutiondeficit}) makes the damping vanish on a wall-resolved spanwise mesh. The first factor in $f_d$ suppresses damping in the viscous sublayer and makes it zero at the wall. The second confines it to distances of order $\Delta_z$. The damping function uses the same eddy length $\ell_v^+$ as (\ref{eq:resolutiondeficit}), so the rate coefficient $C_r$ is the only additional constant. On the present meshes $C_r\Delta_e^+f_d\le0.021$, so the damping time is at least about $50$ shear times $1/|S|$.

In the algorithm, (\ref{eq:relaxation}) is integrated exactly over one step on each wall-parallel plane, after the macroscopic update,
\begin{equation}
 w'\mapsto e^{-\omega_r\Delta t}\,w',
 \label{eq:discreterelaxation}
\end{equation}
with the internal energy adjusted to conserve total energy in each cell. Cell mass is unchanged. Since $\omega_r$ is uniform on each plane and $w'$ has zero density-weighted plane mean, the plane-integrated spanwise momentum is conserved. Individual cell momenta can change. The damping is applied to the wave component by assigning the entire change in $\bm W$ to $\bm H$ in (\ref{eq:partition}), with $\bm P$ held fixed. Particles sampled in subsequent steps draw their fluctuation energy from the wave state through (\ref{eq:birthenergy}).

\subsection{Adjustment of the particle velocity covariance on coarse meshes}\label{sec:transfer}
Damping acts directly on the resolved spanwise velocity. Through continuity, the near-wall vortices also couple spanwise and wall-normal motion. A reduction in wall-normal fluctuations can therefore affect both $R_{yy}^{\mathrm{res}}$ and the Reynolds shear stress $-\bar\rho R_{xy}^{\mathrm{res}}$. The closure first adjusts the stress assigned to newly sampled particles in each layer to account for these local changes. A second adjustment to the covariance of the sampled velocities accounts for the energy removed by damping across all layers.

\emph{Local adjustment of the particle stresses.} The resolved energy $k=\tfrac{1}{2}R_{ii}^{\mathrm{res}}$, fed by the production $\mathcal P=|R_{xy}^{\mathrm{res}}S|$, is renewed on the time scale $k/\mathcal P$, so a velocity amplitude is renewed at the rate $\mathcal P/(2k)$. The relaxation removes the cross-stream amplitude at the rate $\omega_r$, and the ratio of the two rates is
\begin{equation}
 x=\frac{2\omega_rk}{\mathcal P}=2C_r\Delta_e^+f_d\,\frac{k}{|R_{xy}^{\mathrm{res}}|}.
 \label{eq:structuralloss}
\end{equation}
The mean shear cancels in $x$, leaving a dependence on the relaxation strength and the resolved anisotropy, evaluated from the running statistics. Balancing renewal at rate $\mathcal P/(2k)$ against damping at rate $\omega_r$ gives an estimated fluctuation amplitude of $1/(1+x)$ times its undamped value. The wall-normal variance scales with the square of this amplitude. If production sustains the streamwise fluctuation, the corresponding factors for the resolved wall-normal variance and shear stress are $(1+x)^{-2}$ and $(1+x)^{-1}$, respectively. In both flows the ratio of resolved wall-normal variances with and without relaxation lies between these estimates for $4\le d^+\le20$ (Appendix~\ref{app:relaxparameters}). The particle shear target increases by the estimated loss of resolved shear. The wall-normal target uses the inferred variance $(1+x)^2R_{yy}^{\mathrm{res}}$ in the absence of relaxation. With a superscript $(0)$ marking the values before the energy return below,
\begin{equation}
 s\tau_{\mathrm{tot}}\;\mapsto\;s\tau_{\mathrm{tot}}-x\bar\rho R_{xy}^{\mathrm{res}},\qquad
 \bar\alpha\Sigma_{yy}^{(0)}=\max\big\{(1+g_r)(1+x)^2-1,\;g_{\min}\big\}R_{yy}^{\mathrm{res}}.
 \label{eq:takeover}
\end{equation}
Where the relaxation is inactive, $x=0$ and (\ref{eq:takeover}) reduces to (\ref{eq:vvtarget}) and (\ref{eq:sheartarget}).

\emph{Energy return from the integrated balance.} The local rate ratio $x$ does not account for the reduction in resolved fluctuations farther from the wall, where the relaxation is weak (Appendix~\ref{app:relaxparameters}). This reduction is estimated from the energy budget of the relaxation. Summed over the wall-parallel planes $j$ of thickness $\Delta y_j$, the power removed by the relaxation, the resolved production, the resolved kinetic energy and the total (resolved plus particle-target) wall-normal stress are
\begin{equation}
 \begin{gathered}
 \mathcal D_r=\sum_j\omega_{r,j}\bar\rho_jR_{zz,j}^{\mathrm{res}}\Delta y_j,\qquad
 \mathcal P_g=\sum_j\bar\rho_j|R_{xy,j}^{\mathrm{res}}S_j|\Delta y_j,\\
 \mathcal K_g=\sum_j\bar\rho_jk_j\Delta y_j,\qquad
 \mathcal V_g=\sum_j\bar\rho_j\big(R_{yy,j}^{\mathrm{res}}+\bar\alpha_j\Sigma_{yy,j}^{(0)}\big)\Delta y_j.
 \end{gathered}
 \label{eq:energybudget}
\end{equation}
The ratio $X=\mathcal D_r/\mathcal P_g$ estimates the fraction of resolved production converted into internal energy by damping. Newly sampled particles draw their fluctuation energy from this reservoir through (\ref{eq:birthenergy}). A residence time of one resolved turnover time $\mathcal K_g/\mathcal P_g$ gives a nominal energy increment $X\mathcal K_g$. Distributing this increment in proportion to the wall-normal stress gives the scale factor
\begin{equation}
 \beta=1+X\,\frac{\mathcal K_g}{\mathcal V_g}.
 \label{eq:energyreturn}
\end{equation}
In the calculations with local stress adjustment but no energy return, the predicted $\beta$ differs by at most about $0.04$ from the ratio of DNS to computed total wall-normal stress averaged over the bands specified in Appendix~\ref{app:relaxparameters}. At the relaxation strength in table~\ref{tab:closureparameters}, the predicted factors are $1.16$ in the channel and $1.22$ in Couette flow.

\emph{Effect on the sampled velocity distribution.} The factor $\beta$ applies to the total wall-normal stress target before imposing the lower bound $g_{\min}$. Where this bound is already active in (\ref{eq:takeover}), the increase is smaller and may vanish. The shear covariance $\Sigma_{xy}$ is scaled by $\sqrt{\beta}$. The streamwise variance $\Sigma_{xx}$ receives the same increment as $\Sigma_{yy}$, or a larger one if required by the correlation bound $r_c$. We leave $\Sigma_{zz}$ at its value before energy return to avoid adding energy to the spanwise component just damped. The resulting covariance is given by
\begin{equation}
 \begin{gathered}
 \bar\alpha\Sigma_{yy}=\max\big\{(1+g_r)(1+x)^2\beta-1,\;g_{\min}\big\}R_{yy}^{\mathrm{res}},\qquad
 \Sigma_{xy}=\beta^{1/2}\,\Sigma_{xy}^{(0)},\\
 \Sigma_{xx}=\max\left(\Sigma_{xx}^{(0)}+\Sigma_{yy}-\Sigma_{yy}^{(0)},\,\frac{\Sigma_{xy}^2}{r_c^2\Sigma_{yy}}\right),\qquad
 \Sigma_{zz}=\Sigma_{zz}^{(0)}.
 \end{gathered}
 \label{eq:returnedcovariance}
\end{equation}
Here $\Sigma_{yy}^{(0)}$ is given by (\ref{eq:takeover}), $\Sigma_{xy}^{(0)}$ by (\ref{eq:sheartarget}) with the shear target of (\ref{eq:takeover}), and $\Sigma_{xx}^{(0)}$ and $\Sigma_{zz}^{(0)}$ by (\ref{eq:birthshape}) evaluated with $\Sigma_{yy}^{(0)}$ and $\Sigma_{xy}^{(0)}$. With $\beta=1$, (\ref{eq:returnedcovariance}) reduces to the covariance obtained with the local stress adjustment alone, and with $x=0$ and $\beta=1$ it reduces to \S\ref{sec:sampling}. The lower bound $g_{\min}$ acts only in the outer layer, where the relaxation is inactive. Table~\ref{tab:relaxsensitivity} in Appendix~\ref{app:relaxparameters} compares the factor $\sqrt{\beta}$ in $\Sigma_{xy}$ with $1$ and $\beta$.

\subsection{Update of the near-wall closure}\label{sec:closureorder}
For each wall, the plane statistics are averaged exponentially at the end of each step with time scale $T_w=5h/U_{\mathrm{ref}}$, where $h$ is the half-gap and $U_{\mathrm{ref}}$ is the channel bulk velocity $U_b$ or the Couette wall speed $U_w$. Every 25 steps, the mass fractions, stress targets and damping rates are evaluated in each layer. The energy balance over all layers then gives $\beta$ in (\ref{eq:energyreturn}). Between updates, $\chi$, $\bm\Sigma$ and $\omega_r$ remain fixed. The shear target, damping and stress adjustments start after $T_w$.

\subsection{Choice of model constants for wall turbulence in WPTS}\label{sec:constants}
Table~\ref{tab:closureparameters} distinguishes prescribed constants and bounds, coefficients fitted to the resolution deficit, and parameters governing near-wall stress and energy transfer. The ratios $x$ and $\beta$ follow from the balances in \S\ref{sec:transfer}.

The first group contains standard constants of wall turbulence and prescribed bounds. Near the wall, $\chi_{\max}$ limits the target particle mass fraction and $r_c$ sets the minimum $\Sigma_{xx}$ for a prescribed shear. In both flows, the bound involving $C_s$ in (\ref{eq:shearshare}) was active in the second cell layer from each wall at each output time during the averaging interval.

The second group describes the resolution deficit of the underlying scheme. The coefficients of $g_r$ and $s_0$ and the lower bound $g_{\min}$ are obtained by fitting the deficits of the resolved wall-normal stress and shear stress relative to DNS in iLES calculations of both flows with the same GKS on three meshes of this family, including those of table~\ref{tab:cases}. The fit uses the spanwise spacing $\Delta_z^+$ as the resolution variable. In (\ref{eq:resolutiondeficit}) and (\ref{eq:shearshare}) the excess $\Delta_e^+$ takes its place, with the same coefficients, so that particle sampling ceases at the wall-resolved limit; on the present meshes $g_r$ and $s_0$ are then about $0.64$ and $0.69$ of the fitted functions.

The third group controls near-wall relaxation and the adjustment of the particle stresses. The rate coefficient $C_r$, the exponent of $\beta$ in the particle shear and the residence time of the returned energy are set on the present meshes, and the wall length of $f_d$ is taken equal to $\ell_v^+$.

The channel and Couette calculations therefore assess the closure on the flows and mesh family used for calibration. For the variants in table~\ref{tab:relaxsensitivity} (Appendix~\ref{app:relaxparameters}), the wall traction stays within $3.1\%$ of DNS and the summed Reynolds-stress error is $23$--$43\%$ of the iLES value.

\begin{table}
\centering\footnotesize
\setlength{\tabcolsep}{4pt}
\begin{tabular}{@{}l l >{\raggedright\arraybackslash}p{5.2cm}@{}}
\toprule
Constant & Value & Physical role and source\\
\midrule
\multicolumn{3}{@{}l}{\emph{Standard constants and prescribed bounds}}\\
von K\'arm\'an constant $\kappa$ & $0.41$ & Logarithmic-layer shear in $\phi_s$ \citep{Pope2000}\\
Spanwise resolution limit $\Delta_0^+$ & $15$ & Wall-resolved LES criterion \citep{PiomelliBalaras2002,ChoiMoin2012}\\
Target mass fraction limit $\chi_{\max}$ & $0.2$ & Near-wall sampling limit. Estimated mean $\bar\alpha\approx0.125$\\
Correlation bound $r_c$ & $0.9$ & Realisability margin of $\bm\Sigma$; active near the wall\\
Shear-to-normal bound $C_s$ & $10$ & Prescribed bound on the initial shear target in (\ref{eq:shearshare})\\
\addlinespace
\multicolumn{3}{@{}l}{\emph{Resolution deficit of the underlying scheme (fitted to iLES against DNS)}}\\
Eddy-size law $(\ell_v^+,b_v)$; exponent $p_v$ & $(9,\,1.35)$; $1.2$ & Missing wall-normal stress, (\ref{eq:resolutiondeficit})\\
Outer-layer lower bound $g_{\min}$ & $0.2$ & Smallest outer-layer deficit on this mesh family, (\ref{eq:vvtarget})\\
Shear fraction $(c_s,a_s)$; reference spacing & $(0.0043,\,6)$; $24$ & Missing shear stress with cubic wall damping, (\ref{eq:shearshare})\\
\addlinespace
\multicolumn{3}{@{}l}{\emph{Near-wall transfer (set on the present meshes, Appendix~\ref{app:relaxparameters})}}\\
Relaxation coefficient $C_r$ & $6.23\times10^{-4}$ & $C_r\Delta_e^+=0.020$ (channel), $0.021$ (Couette)\\
Exponent of $\beta$ in $\Sigma_{xy}$ & $1/2$ & Shear grows with the wall-normal amplitude\\
Residence time of returned energy & $\mathcal K_g/\mathcal P_g$ & One resolved turnover time, (\ref{eq:energyreturn})\\
Wall length of $f_d$ & $\ell_v^+$ & Same near-wall eddy length as in (\ref{eq:resolutiondeficit})\\
\addlinespace
\multicolumn{3}{@{}l}{\emph{Derived without further constants}}\\
Rate ratio $x$; return factor $\beta$ & -- & Damping and renewal rates (\ref{eq:structuralloss}); energy budget (\ref{eq:energyreturn})\\
\bottomrule
\end{tabular}
\caption{Constants of the wall-flow closure. The same values are used for channel and plane Couette flows. Section~\ref{sec:closureorder} gives the update interval and Appendix~\ref{app:implementation} lists the numerical bounds.}\label{tab:closureparameters}
\end{table}

For $\Delta_z^+\le\Delta_0^+$, the excess spacing $\Delta_e^+$ vanishes, so particle sampling and near-wall damping cease. With no particles remaining, the scheme reduces to the underlying GKS by (\ref{eq:gkslimit}).

\section{Results}\label{sec:results}
The comparisons focus on the wall traction, the wall-normal velocity variance, the Reynolds shear stress and the streamwise and spanwise velocity variances near the wall.

\subsection{Flow configurations and meshes}\label{sec:configuration}
The test cases are a pressure-driven channel and plane Couette flow. The channel has half-height $h$ and constant mass-weighted bulk velocity $U_b=1$. The Couette walls move at $\pm U_w$, with $U_w=1$ and $Re_w=U_wh/\nu=1500$. Both flows are periodic in the streamwise and spanwise directions. No wall model is used. Table~\ref{tab:cases} gives the domains and meshes.

\begin{table}
\centering\small
\begin{tabular}{lll}
\toprule
Quantity & Channel & Plane Couette\\
\midrule
$L_x\times L_y\times L_z$ & $2\pi\times2\times\pi$ & $8\pi\times2\times4\pi$\\
$N_x\times N_y\times N_z$ & $12\times32\times12$ & $24\times32\times24$\\
$\nu$; $U_{\mathrm{ref}}$ & $0.00035$; $U_b=1$ & $1/1500$; $U_w=1$\\
$Re_{\tau,D}$ & $182.1$ & $92.9$\\
$\Delta_{x,D}^+,\ \Delta_{z,D}^+$ & $95.3,\ 47.7$ & $97.3,\ 48.7$\\
First centre $d_D^+$ & $0.94$ & $0.68$\\
$\Delta t$ & $0.0005$ & $0.0008$\\
\bottomrule
\end{tabular}
\caption{Computational configurations. Lengths use $h$, velocities use $U_{\mathrm{ref}}$, and time uses $h/U_{\mathrm{ref}}$. The Mach number based on $U_{\mathrm{ref}}$ is $0.3$ in both flows. Subscript D denotes the DNS friction scale.}\label{tab:cases}
\end{table}

The meshes place the first cell centre within one DNS wall unit, but their spanwise spacing of $48$--$49$ wall units gives only about two cells per near-wall streak spacing. The streamwise spacing lies within the range reported by \citet{Georgiadis2009} for wall-resolved LES, but the spanwise spacing exceeds their upper value of $40$ wall units. The present calculations thus complement the wall-modelled WPTS of \citet{Yang2026Equations}, where comparable wall-parallel spacings are combined with a wall model and a coarse wall-normal mesh.

WPTS, iLES and WALE use the same high-order GKS discretisation and the same meshes. The calculation without particles and relaxation is the iLES reference. The WALE calculation uses the model of \citet{Nicoud1999} with the constant coefficient $C_w=0.5$ and filter width $V^{1/3}$. A fourth calculation retains the particle closure of \S\ref{sec:times}--\ref{sec:sampling} but omits the near-wall relaxation of \S\ref{sec:nearwall} ($C_r=0$). This also removes the associated covariance adjustments. The calculation is labelled `WPTS, no relaxation'. The DNS references are those of \citet{LeeMoser2015} for the channel and \citet{LeeMoser2018} for Couette flow. Profiles are folded onto one half-domain and use the DNS friction velocity of each flow, except in figure~\ref{fig:meanown}. Appendix~\ref{app:statistics} defines the averaging, the reconstructed stresses and the profile errors.

\subsection{Wall traction and mean velocity}
Table~\ref{tab:performance} gives the mean wall traction. The iLES traction is $8.7\%$ and $6.5\%$ below DNS in the channel and in Couette flow, and the WALE traction is about $20\%$ below DNS in both. WPTS gives $0.981\pm0.025$ and $1.003\pm0.004$ of the DNS value. Both estimates differ from DNS by less than one standard error. Without near-wall relaxation, WPTS overpredicts the wall traction, giving ratios of $1.039$ and $1.018$.

\begin{table}
\centering\small
\begin{tabular}{lcccc}
\toprule
Flow & iLES & WALE & WPTS, no relaxation & WPTS\\
\midrule
Channel & 0.913 & 0.792 & $1.039\pm0.009$ & $0.981\pm0.025$\\
Plane Couette & 0.935 & 0.796 & $1.018\pm0.010$ & $1.003\pm0.004$\\
\bottomrule
\end{tabular}
\caption{Mean wall traction normalised by DNS, $\tau_w/\tau_{w,D}$. WPTS uncertainties are standard errors from ten block means (Appendix~\ref{app:statistics}).}\label{tab:performance}
\end{table}

\begin{figure}[!htbp]
\centering
\includegraphics[width=.98\textwidth]{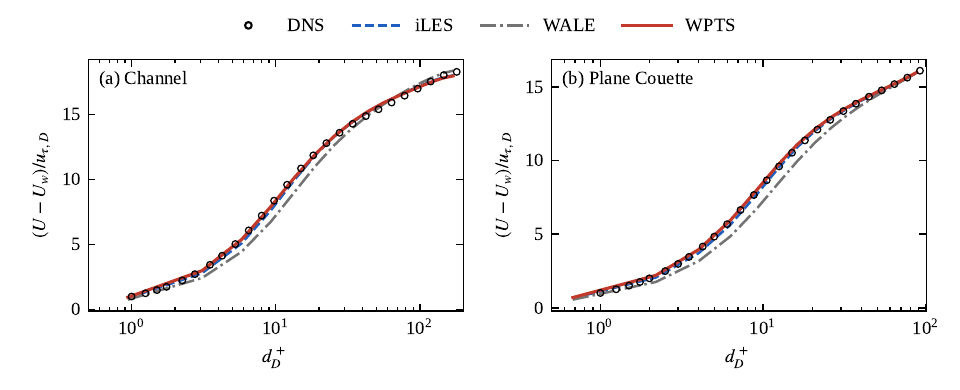}
\caption{Mean velocity in (a) channel flow and (b) plane Couette flow. All profiles are scaled with $u_{\tau,D}$: $(U-U_w)/u_{\tau,D}$ against $d_D^+=du_{\tau,D}/\nu$, where $U_w$ is the velocity of the wall associated with the displayed half-domain (zero in the channel).}\label{fig:mean}
\end{figure}

\begin{figure}[!htbp]
\centering
\includegraphics[width=.98\textwidth]{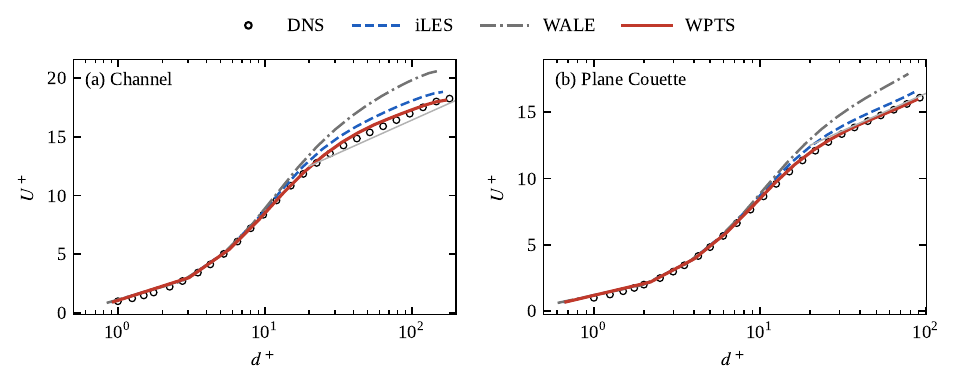}
\caption{Mean velocity in each calculation's own wall units, $d^+=du_\tau/\nu$ and $U^+=(U-U_w)/u_\tau$, with $u_\tau=u_{\tau,\mathrm{eq}}$: (a) channel flow and (b) plane Couette flow. The thin grey line is $U^+=\ln d^+/0.41+5.2$.}\label{fig:meanown}
\end{figure}

Figure~\ref{fig:mean} shows the mean velocity profiles scaled by the DNS friction velocity, and figure~\ref{fig:meanown} shows the same profiles in wall units based on each calculation's own friction velocity (equation~(\ref{eq:appendixfriction}) in Appendix~\ref{app:statistics}). The relative profile errors $E_U$ of WPTS are $1.3\%$ and $0.8\%$, against $1.7\%$ and $0.9\%$ for iLES and $4.7\%$ and $5.5\%$ for WALE (table~\ref{tab:profileerrors}). In its own wall units the WALE profile lies above the DNS profile in the outer layer, consistent with its low wall traction.


\subsection{Reynolds stress profiles}\label{sec:profiles}
\begin{figure}[!htbp]
\centering
\includegraphics[width=.98\textwidth]{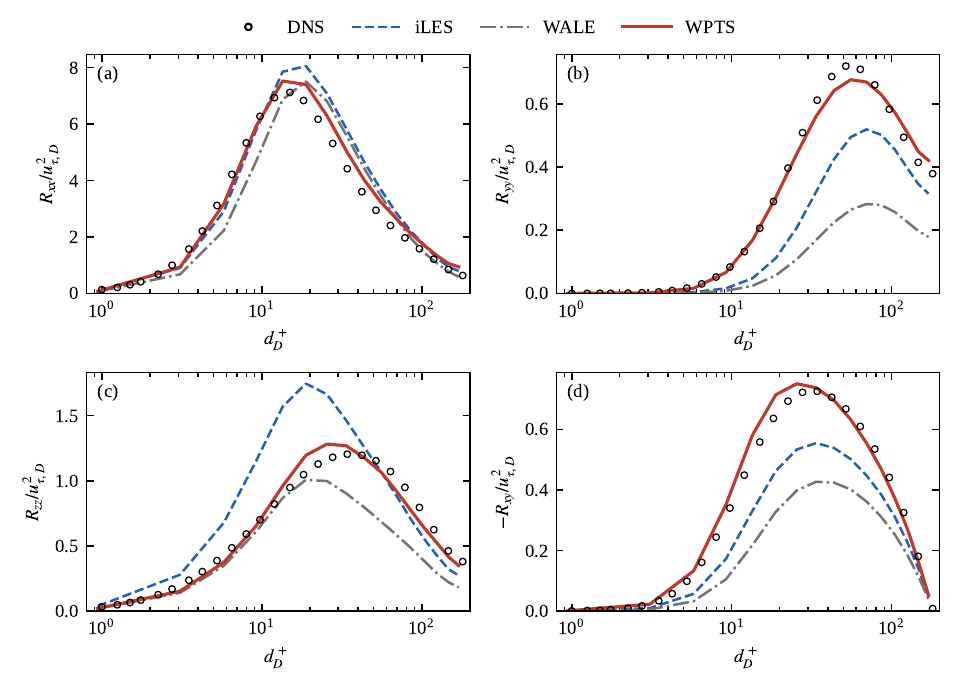}
\caption{Channel stresses: (a) streamwise, (b) wall-normal, (c) spanwise and (d) shear. The WPTS profiles include both resolved and particle contributions. The iLES and WALE profiles show the resolved stresses. All curves are scaled with $u_{\tau,D}^2$.}\label{fig:channelstress}
\end{figure}

\begin{figure}[!htbp]
\centering
\includegraphics[width=.98\textwidth]{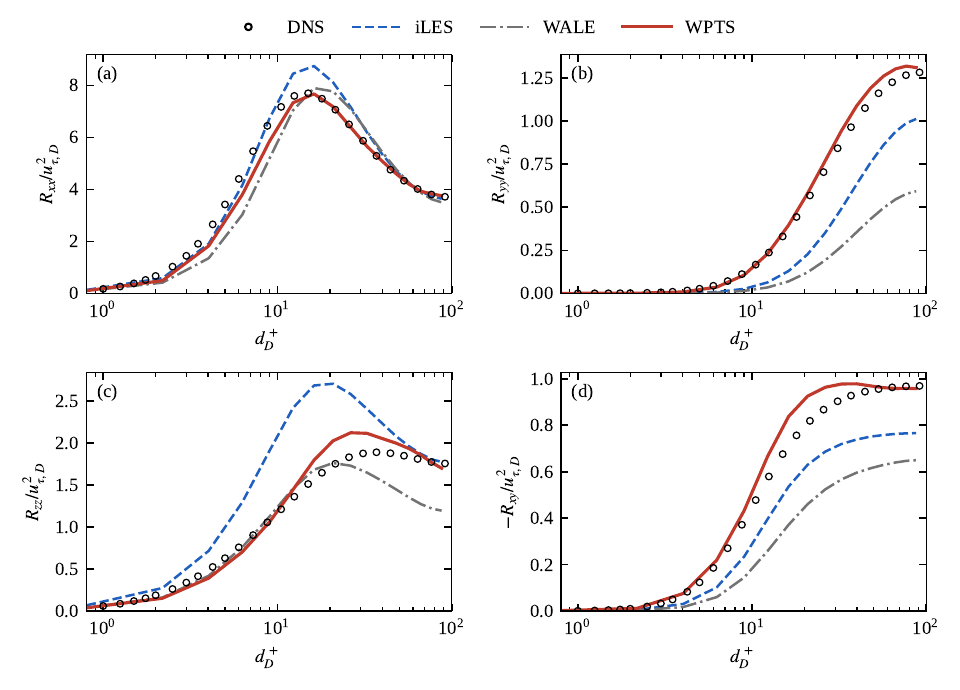}
\caption{Plane Couette stresses, with the component order and scaling of figure~\ref{fig:channelstress}.}\label{fig:couettestress}
\end{figure}

Figures~\ref{fig:channelstress} and \ref{fig:couettestress} show profiles of the four Reynolds stress components, and table~\ref{tab:profileerrors} gives their relative errors. In iLES the wall-normal variance is $11$--$36\%$ of the DNS value for $2\lesssim d_D^+\lesssim20$, and the shear stress is about $40$--$79\%$ of the DNS value across the half-domain. The spanwise variance exceeds DNS by $56$--$80\%$ between $d_D^+\approx6$ and $20$. WPTS reduces both the deficit in wall-normal motion and the excess spanwise variance. The wall-normal and shear errors fall from $34.0\%$ and $26.0\%$ to $6.0\%$ and $6.7\%$ in the channel, and from $32.8\%$ and $22.5\%$ to $5.7\%$ and $8.0\%$ in Couette flow. The spanwise errors fall from $39.0\%$ and $38.3\%$ to $9.1\%$ and $10.0\%$, and the streamwise errors from $20.5\%$ and $10.3\%$ to $10.7\%$ and $6.6\%$.


\begin{table}
\centering\small
\begin{tabular}{llccccc}
\toprule
Flow & Method & $E_U$ & $E_{xx}$ & $E_{yy}$ & $E_{zz}$ & $E_{xy}$\\
\midrule
Channel & iLES & 1.7 & 20.5 & 34.0 & 39.0 & 26.0\\
 & WALE & 4.7 & 19.6 & 62.9 & 32.2 & 43.6\\
 & WPTS, no relaxation & 1.8 & 23.5 & 7.2 & 52.1 & 3.4\\
 & WPTS & 1.3 & 10.7 & 6.0 & 9.1 & 6.7\\
\addlinespace
Plane Couette & iLES & 0.9 & 10.3 & 32.8 & 38.3 & 22.5\\
 & WALE & 5.5 & 13.5 & 60.7 & 20.6 & 38.6\\
 & WPTS, no relaxation & 1.5 & 12.1 & 12.5 & 39.2 & 2.0\\
 & WPTS & 0.8 & 6.6 & 5.7 & 10.0 & 8.0\\
\bottomrule
\end{tabular}
\caption{Relative $L_2$ profile errors in per cent, calculated with equation~(\ref{eq:profileerror}) in Appendix~\ref{app:statistics}. WPTS stresses are reconstructed from the resolved and particle contributions. The iLES and WALE errors refer to the resolved stresses.}\label{tab:profileerrors}
\end{table}

For $d_D^+\lesssim9$, WPTS underpredicts the tangential variances, most clearly the Couette streamwise variance, which is $0.62$--$0.89$ of the DNS value for $2\lesssim d_D^+\lesssim9$. The spanwise variance exceeds DNS by $5$--$17\%$ over much of the range $12\lesssim d_D^+\lesssim40$. In channel flow, the streamwise variance is about $10$--$26\%$ above DNS from $d_D^+\approx19$ to $147$. In the layer nearest the centreplane ($d_D^+\approx170$), the reconstructed variance is $0.942$ in DNS wall units, compared with $0.662$ in DNS, a local excess of $42\%$. In the buffer layer, the reconstructed shear stress exceeds DNS by up to $14\%$ in channel flow and $18\%$ in Couette flow. The reconstruction includes the velocity moments of newly sampled particles (Appendix~\ref{app:statistics}), whose transport during their first step is included in the wave flux. The mean momentum balance provides a separate estimate of the turbulent shear stress, $\tau_{\mathrm{tot}}-\mu\,\partial_Y\widetilde U$ (see Appendix~\ref{app:statistics} for the velocity gradient), with relative profile errors of $5.1\%$ and $1.5\%$, respectively.

\begin{figure}[!htbp]
\centering
\includegraphics[width=.98\textwidth]{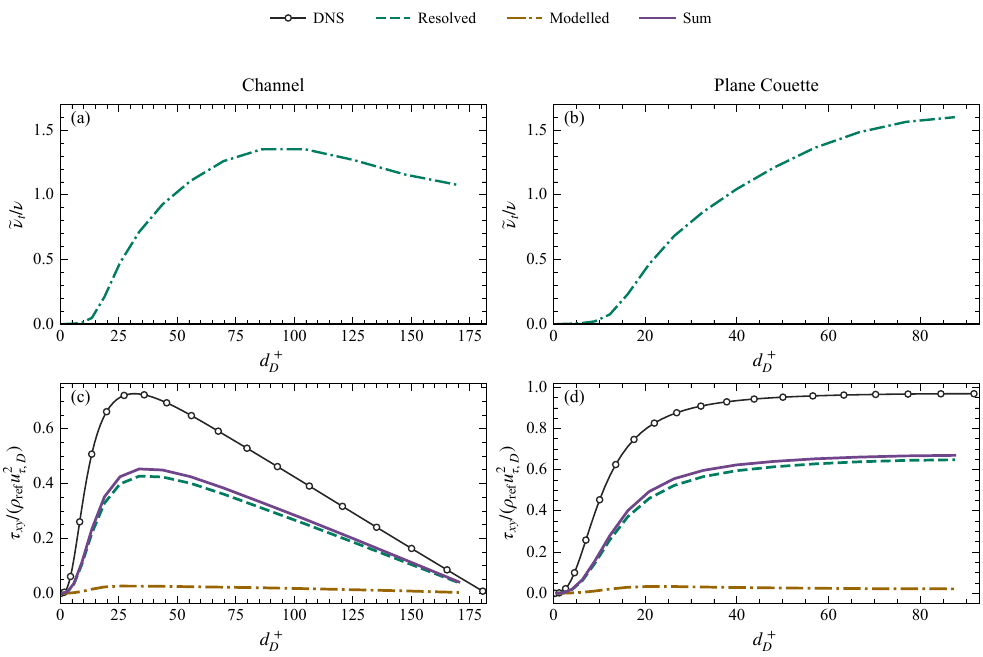}
\caption{WALE eddy viscosity relative to molecular viscosity (a,b), and resolved, modelled and combined shear compared with DNS (c,d). Columns distinguish channel and plane Couette flow. The shear uses the DNS wall-traction scale.}\label{fig:wale}
\end{figure}

In both flows the resolved wall-normal variance and shear stress are lower in WALE than in iLES (figures~\ref{fig:channelstress} and \ref{fig:couettestress}). The error in the WALE wall-normal variance exceeds $60\%$. Even with the modelled contribution, the WALE shear stress remains below DNS (figure~\ref{fig:wale}), as does the wall traction. In WPTS, the sampled wall-normal velocity fluctuations and their correlation with the streamwise fluctuations contribute directly to these stresses.

\subsection{Role of the near-wall relaxation}\label{sec:roles}
\begin{figure}[!htbp]
\centering
\includegraphics[width=.98\textwidth]{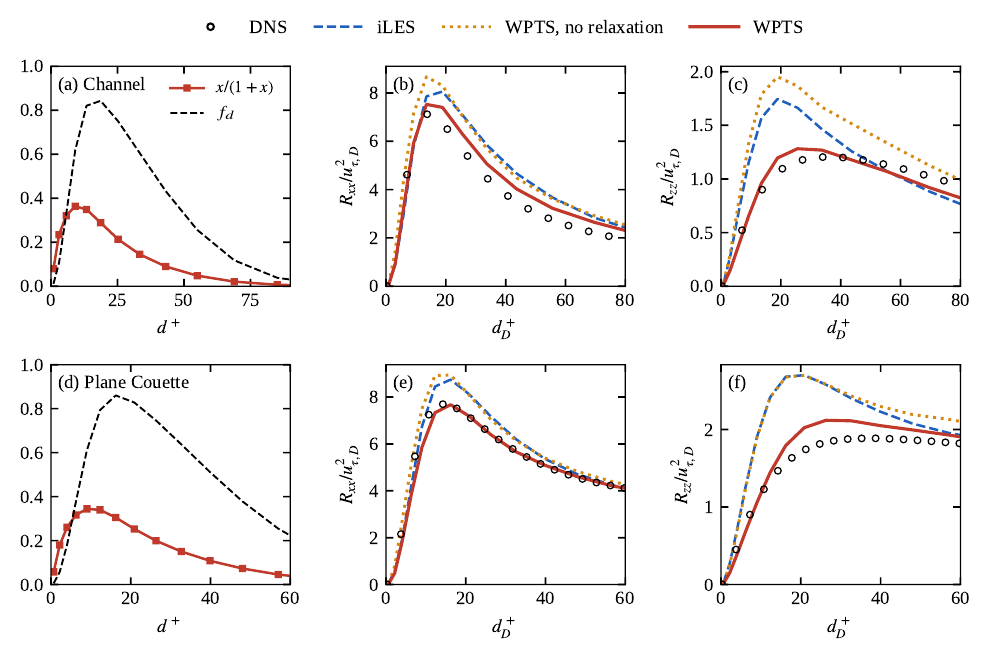}
\caption{Near-wall relaxation in channel flow (top) and plane Couette flow (bottom). (a,d) Estimated fractional reduction in resolved shear stress $x/(1+x)$, evaluated using the time average of $x$ from (\ref{eq:structuralloss}), and wall-damping factor $f_d$, in the nominal wall units of the closure. (b,e) Streamwise and (c,f) spanwise variance of iLES, WPTS without relaxation and full WPTS, compared with DNS.}\label{fig:relaxation}
\end{figure}

The two WPTS calculations differ in both the near-wall relaxation and the associated covariance adjustments (table~\ref{tab:profileerrors}, figure~\ref{fig:relaxation}). Without relaxation, the errors in wall-normal variance and shear stress are $7.2\%$ and $3.4\%$ in the channel and $12.5\%$ and $2.0\%$ in Couette flow. The excess spanwise variance in the resolved flow near the wall persists. The spanwise error is $52.1\%$ in the channel and $39.2\%$ in Couette flow, no smaller than in iLES, and the spanwise variance reaches twice the DNS value near $d_D^+=13$ in the channel. The wall traction exceeds the DNS value by $4\%$ and $2\%$.

With relaxation and the covariance adjustments, the spanwise variance near $d_D^+\approx13$ falls to within $8\%$ of DNS in both flows. The streamwise variance also decreases there, consistent with the coupling described in \S\ref{sec:transfer}. The estimated fractional reduction in resolved shear stress, $x/(1+x)$, peaks at about $0.35$ near $d^+\approx9$ in both flows, while $f_d$ peaks near $d^+\approx15$--$20$ (figure~\ref{fig:relaxation}a,d). The budget in (\ref{eq:energybudget}) gives $X=4.1\%$ in the channel and $5.4\%$ in Couette flow. The error in wall-normal variance decreases to $6.0\%$ and $5.7\%$, while the shear error increases from $3.4\%$ and $2.0\%$ to $6.7\%$ and $8.0\%$.

\subsection{Wave\texorpdfstring{--}{\unichar{8211}}particle stress decomposition and particle statistics}
\begin{figure}[!htbp]
\centering
\includegraphics[width=.98\textwidth]{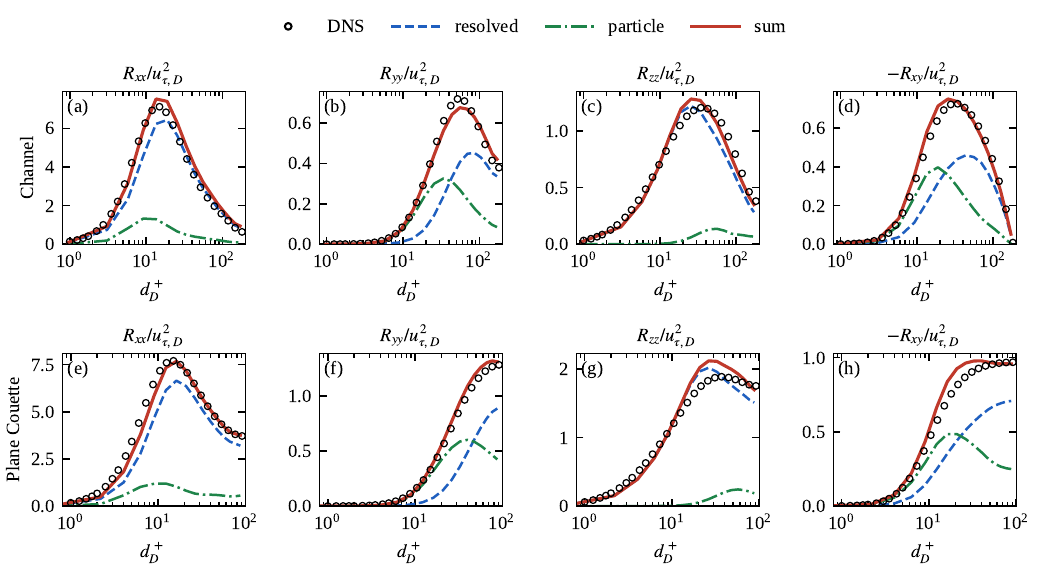}
\caption{Resolved and particle contributions to the reconstructed WPTS stresses in channel flow (top) and plane Couette flow (bottom). The red curve shows the total reconstructed stress $R_{ij}^{\mathrm{rec}}=R_{ij}^{\mathrm{res}}+R_{ij}^{P}$. The particle moments $R_{ij}^{P}$ include newly sampled particles (equation~(\ref{eq:appendixreconstructedstress}) in Appendix~\ref{app:statistics}).}\label{fig:split}
\end{figure}

Figure~\ref{fig:split} shows the resolved and particle contributions to the reconstructed Reynolds stresses. The relative particle contribution is largest in the wall-normal and shear components. Summed over the layers in $10\le d_D^+<40$, the particles represent $68\%$ of the wall-normal variance and $51\%$ of the shear stress in the channel, and $67\%$ and $49\%$ in Couette flow. For $3\le d_D^+<10$ the shares are $87\%$ and $70\%$ in both flows. Particle transport also modifies the resolved field, so the resolved contribution differs from the iLES stresses. The particle spanwise variance is small near the wall, as set by the sampled velocity distribution (\ref{eq:birthshape}), and particles account for less than $5\%$ of the spanwise variance summed over the layers in $3\le d_D^+<40$.

\begin{figure}[!htbp]
\centering
\includegraphics[width=.98\textwidth]{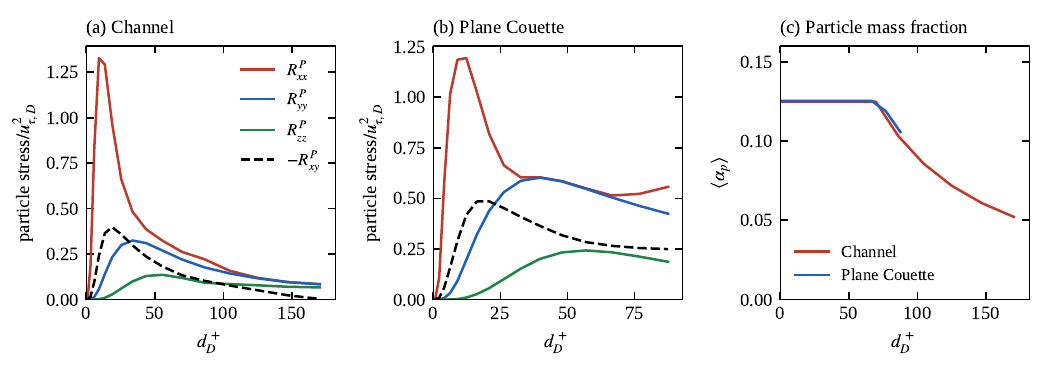}
\caption{Particle stress contributions in (a) channel flow and (b) plane Couette flow, in DNS units, and (c) mean particle mass fraction.}\label{fig:particlestress}
\end{figure}

The particle contribution varies with the mean shear across the channel and the Couette gap (figure~\ref{fig:particlestress}). Near the wall, the particle streamwise variance is large, because the realisability bound in (\ref{eq:birthshape}) requires streamwise energy to accompany the prescribed shear. At the layer nearest the channel centreplane the particle normal stresses are $0.085$, $0.085$ and $0.067$ in DNS units and the particle shear is $0.003$, so the contribution to shear stress there is small. Couette flow retains a particle shear of $0.25$ in the layer nearest the centreplane, because its mean shear does not vanish there. In both flows the mean particle mass fraction is approximately $0.125$ for $d_D^+\lesssim65$, in agreement with the stationary estimate (\ref{eq:populationweights}) for $\chi=\chi_{\max}$. It decreases towards the centre as the mesh resolves more of the motion.

\begin{figure}[!ht]
\centering
\includegraphics[width=.65\textwidth]{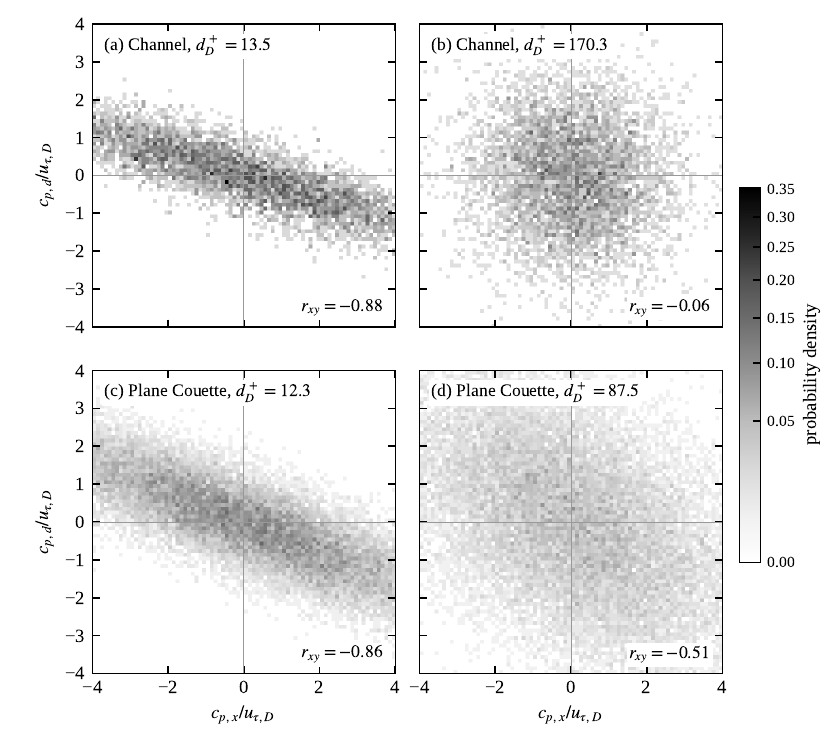}
\caption{Mass-weighted joint probability density of the particle velocity relative to the host cell, $\bm c_p=\bm v_p-\bm U_{\mathrm{cell}}$, from one instantaneous WPTS field: (a,b) channel flow, (c,d) plane Couette flow; (a,c) the layer near $d_D^+=13$, (b,d) the layer nearest the centreplane. Both halves of the domain are included. The component $c_{p,d}$ is directed away from the nearest wall, and in the upper half of plane Couette flow $c_{p,x}$ also changes sign, so that both halves are shown in the orientation of the lower wall. Each density is normalised over the velocity range shown. The mass-weighted correlation $r_{xy}$ between $c_{p,x}$ and $c_{p,d}$ includes all particles in the selected layers.}\label{fig:particlepdf}
\end{figure}

The particle velocities show how this shear is carried. Figure~\ref{fig:particlepdf} gives the mass-weighted joint distribution of the velocity relative to the host cell, $\bm c_p=\bm v_p-\bm U_{\mathrm{cell}}$, where $\bm U_{\mathrm{cell}}$ is the cell velocity formed from the total cell mass and momentum. In the layer at $d_D^+\approx13$ the distribution is an elongated ellipse aligned with the second and fourth quadrants. The correlation coefficient is $-0.88$ in channel flow and $-0.86$ in Couette flow, and the streamwise r.m.s.\ value is two to three times the wall-normal one ($3.17$ and $1.06$ in the channel, $2.99$ and $1.33$ in Couette flow, in units of $u_{\tau,D}$). The inclination of the distribution reflects the prescribed velocity covariance (\ref{eq:birthcovariance}), in which $s\tau_{\mathrm{tot}}$ sets the shear target and the correlation bound constrains the streamwise variance. In the layer nearest the channel centreplane, the streamwise and wall-normal fluctuations have nearly equal r.m.s.\ values and a correlation of $-0.06$. In Couette flow, where $\tau_{\mathrm{tot}}$ is uniform, the central distribution remains inclined, with correlation $-0.51$; the time-averaged particle stresses at that layer give the same value.

\FloatBarrier

\begin{figure}[!ht]
\centering
\includegraphics[width=\textwidth]{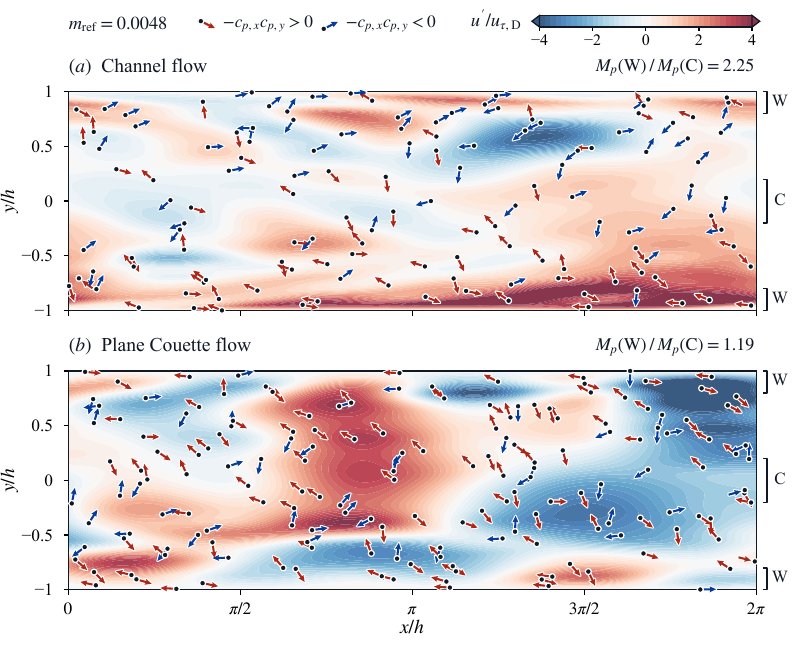}
\caption{Instantaneous streamwise velocity fluctuation $u'/u_{\tau,D}$ and particle positions in ($a$) channel flow and ($b$) plane Couette flow. Shading gives the fluctuation about the instantaneous plane mean, averaged over $0\le z/h<\pi/6$. Black dots mark particles sampled in proportion to their mass. Equal-length arrows show the direction of $\bm c_p=\bm v_p-\bm U_{\mathrm{cell}}$ in the global $x$--$y$ plane. Red and blue indicate positive and negative $-c_{p,x}c_{p,y}$, respectively. The mass ratios use all particles in the wall bands (W, $|y|/h\ge0.8$) and the core (C, $|y|/h<0.2$).}\label{fig:cellparticles}
\end{figure}

Figure~\ref{fig:cellparticles} shows the particle distribution in the snapshots used for figure~\ref{fig:particlepdf}. In the channel, the two wall bands together contain $2.25$ times the particle mass in the equal-volume core. The corresponding ratio in Couette flow is $1.19$. This contrast is consistent with the sharper decrease in mean particle mass fraction towards the channel centre in figure~\ref{fig:particlestress}($c$). In Couette flow, substantial particle mass remains in the core, where the mean shear persists.

\FloatBarrier

\section{Discussion}\label{sec:discussion}
On these meshes, iLES underpredicts the wall-normal variance and Reynolds shear stress and overpredicts the near-wall spanwise variance. The coarse spanwise mesh poorly resolves the vortices of the near-wall cycle \citep{Hamilton1995,JimenezPinelli1999}. The opposite errors in the two variances are consistent with the sensitivity of the individual stresses to grid anisotropy \citep{Rezaeiravesh2018,Haering2019}. In WPTS \citep{Yang2026WPTS,Yang2026Equations}, particles represent unresolved cross-stream fluctuations, while damping converts part of the energy of the resolved spanwise fluctuations into internal energy.

Relative to iLES, WPTS reduces the errors in wall traction and all four Reynolds stress profiles in both flows. The calculation without relaxation already recovers much of the missing wall-normal variance and shear stress. Adding near-wall relaxation and the associated covariance adjustments reduces the excess spanwise variance, although the error in the reconstructed shear stress increases relative to WPTS without relaxation (\S\ref{sec:roles}).

The present closure is formulated for flows with two homogeneous wall-parallel directions. Its inputs are plane averages, the nominal friction velocity $u_{\tau,0}$ and the total shear stress from the plane-averaged momentum balance. For a spatially developing boundary layer or a complex geometry, the plane averages would be replaced by local time- or space-filtered averages, $u_{\tau,0}$ by the friction velocity obtained from the locally averaged wall shear stress, and $\tau_{\mathrm{tot}}$, which has no exact counterpart there, by a local estimate of the turbulent shear stress.

The comparisons at $Re_\tau\lesssim182$ use one realisation per flow on a mesh from the calibration set (\S\ref{sec:constants}). Tests at higher Reynolds numbers and with progressively finer spanwise grids would assess how well the same constants apply beyond these cases. Varying the time step and the nominal particle count $K_p$ would isolate their influence on the predicted stresses. Longer particle lifetimes and inter-particle collisions \citep{Yang2026Equations} may also allow more anisotropy to develop along particle trajectories.

\section{Conclusions}\label{sec:conclusions}
Wave--particle turbulence simulation has been extended to under-resolved wall-bounded turbulence without a wall model, targeting meshes that resolve the wall-normal viscous layer but not the wall-parallel near-wall structures. The shear-stress budget derived from the particle kinetic equation shows that, for short particle lifetimes, the wall-normal and streamwise velocities must be correlated at sampling. Their covariance is set by the local spanwise resolution deficit, the wall distance and the mean shear. Where the spanwise grid is too coarse to resolve the near-wall motion, the resolved spanwise velocity fluctuations are damped at a rate proportional to the mean shear. The kinetic energy removed by damping is converted into internal energy. The local rate ratio and the energy budget of the relaxation determine the increase in the stresses assigned to newly sampled particles. Coupled to a high-order GKS wave solver through a centred estimate of particle transport across cell faces, the formulation conserves mass, momentum and total energy, with the near-wall relaxation conserving momentum per plane, and reduces identically to the GKS iLES when $\Delta_z^+ \le \Delta_0^+$.

For turbulent channel flow ($Re_\tau\approx180$) and plane Couette flow ($Re_w=1500$) on meshes with $\Delta_x^+\approx 95$ and $\Delta_z^+\approx 48$, and with a single set of model constants, WPTS predicts mean wall tractions of $0.981\pm0.025$ and $1.003\pm0.004$ of the DNS values, compared with $0.913$ and $0.935$ for iLES and $0.792$ and $0.796$ for WALE. Relative $L_2$ errors across all four Reynolds stresses are reduced to $6.0$--$10.7\%$ in the channel and $5.7$--$10.0\%$ in Couette flow, down from $20.5$--$39.0\%$ and $10.3$--$38.3\%$ in iLES. In the buffer layer ($10\le d_D^+<40$), the particles represent roughly two-thirds of the wall-normal variance and half of the reconstructed Reynolds shear stress.

\section*{Acknowledgements}
This work was supported by the National Natural Science Foundation of China (Grant No.~92371107) and the Hong Kong Research Grants Council (Grant No.~16208324).

\appendix
\normalsize
\renewcommand{\theHsection}{A.\arabic{section}}
\section{Particle-transfer estimator}\label{app:flux}
Consider an interior face on a uniform mesh of spacing $\Delta$. For a particle with a fixed moment $\phi_p^k$ and a monotone normal displacement $\delta_p=\delta_{p,n}$, $|\delta_p|<\Delta$, the initial positions that lead to a crossing occupy an interval of length $|\delta_p|$. If the position is uniform over the two adjacent cells, the crossing probability is $|\delta_p|/(2\Delta)$. The expected signed transfer is therefore $\phi_p^k\delta_p/(2\Delta)$. Summing over the particles on both sides gives (\ref{eq:centredparticleflux}) directly, without sampling the crossings.

If each position is instead uniform within its host cell $c$, only particles moving towards the face can cross it. With $\Delta_c=V_c/A_f$ and $\delta_{p,\pm}=(\delta_p\pm|\delta_p|)/2$, the expected transfer for displacements smaller than the cell width is
\begingroup
\begin{equation}
 Q_f^{k,\mathrm{up}}=
 \sum_{p\in L}\frac{\phi_p^k\delta_{p,+}}{\Delta_L}
 +\sum_{p\in R}\frac{\phi_p^k\delta_{p,-}}{\Delta_R}
 = Q_f^{k,\mathrm{c}}+\tfrac12(G_L^k-G_R^k),\qquad
 G_c^k=\sum_{p\in c}\frac{\phi_p^k|\delta_p|}{\Delta_c}.
 \label{eq:upwindcentred}
\end{equation}
\endgroup
For smooth moment densities on a uniform mesh, $G_L^k-G_R^k=-\Delta\,\partial_nG^k+O(\Delta^3)$, with $n$ directed from $L$ to $R$. The jump thus gives a first-order diffusive flux. The centred estimate omits this term and is second-order accurate under the same assumptions. The two spatial distributions can therefore give different estimates of mean particle transport near a wall even in the absence of sampling noise.

\section{Numerical parameters and auxiliary relations for WPTS}\label{app:parameters}
\subsection{Particle sampling and numerical bounds}\label{app:implementation}

For a mean pair count $z=M_c/(2m_p)$ in \S\ref{sec:particlestep}, the number of pairs is $\lfloor z\rfloor+1$ with probability $z-\lfloor z\rfloor$ and $\lfloor z\rfloor$ otherwise. No particles are generated where $(R_{xx}^{\mathrm{res}}+R_{yy}^{\mathrm{res}})/2<10^{-4}u_{\tau,0}^2$. The variance target is bounded below by $10^{-12}U_{\mathrm{ref}}^2$, and $|R_{xy}^{\mathrm{res}}|$ in (\ref{eq:structuralloss}) by $10^{-3}k$. The upper bounds on $X$ and $\beta$ are $0.25$ and $2$, respectively.

\subsection{Sensitivity to near-wall damping and energy return}\label{app:relaxparameters}
For each resolved stress we take the ratio of full WPTS to WPTS without relaxation (\S\ref{sec:roles}). With $x$ averaged as in figure~\ref{fig:relaxation}, the wall-normal variance ratio lies between $(1+x)^{-2}$ and $(1+x)^{-1}$ for $4\le d^+\le20$ in both flows. It falls below $(1+x)^{-2}$ in the first two layers of the channel and the first layer of Couette flow. The shear-stress ratio lies below $(1+x)^{-1}$ for $d^+\le20$. Farther from the wall, where $x<0.01$, the two ratios span $0.86$--$1.01$. Full WPTS also includes the local stress adjustment and energy return.

The channel relaxation strength is $C_{\mathrm{ref}}=32.1\,C_r$. For comparison with $\beta$ in \S\ref{sec:transfer}, the ratio of DNS to computed wall-normal stress was averaged over $12\le d^+\le110$ in the channel and $12\le d^+\le93$ in Couette flow. For these runs without energy return, the predicted factor $\beta$ and the measured stress ratio form the following pairs. In the channel they were $(1.16,1.19)$, $(1.18,1.22)$ and $(1.20,1.22)$ for $C_{\mathrm{ref}}=0.020$, $0.025$ and $0.030$, respectively. In Couette flow the corresponding pairs were $(1.22,1.20)$ and $(1.26,1.24)$ for $0.020$ and $0.025$.

Table~\ref{tab:relaxsensitivity} compares relaxation strengths, damping lengths $L_w^+$ and exponents of $\beta$ in the shear covariance (\ref{eq:returnedcovariance}). Here $L_w^+$ replaces $\ell_v^+$ only in the first factor of $f_d$ in (\ref{eq:relaxation}). The eddy length in (\ref{eq:resolutiondeficit}) remains $\ell_v^+=9$. At $L_w^+=12$, larger values of $C_{\mathrm{ref}}$ keep $X$ comparable.

\begin{table}
\centering\small
\begin{tabular}{lcccccc}
\toprule
 & & & \multicolumn{2}{c}{Channel} & \multicolumn{2}{c}{Plane Couette}\\
$C_{\mathrm{ref}}$ & $L_w^+$ & Exponent & $\tau_w/\tau_{w,D}$ & $E_{\mathrm{sum}}$ & $\tau_w/\tau_{w,D}$ & $E_{\mathrm{sum}}$\\
\midrule
$0.020$ & $9$ & $1/2$ & $0.981$ & $0.325$ & $1.003$ & $0.303$\\
$0.020$ & $9$ & $0$ & $1.031$ & $0.510$ & $0.982$ & $0.242$\\
$0.020$ & $9$ & $1$ & $0.990$ & $0.401$ & $0.978$ & $0.255$\\
$0.023$ & $12$ & $1/2$ & $0.977$ & $0.353$ & $0.977$ & $0.246$\\
$0.025$ & $12$ & $1/2$ & $0.979$ & $0.321$ & $0.974$ & $0.238$\\
\addlinespace
\multicolumn{3}{l}{iLES} & $0.913$ & $1.194$ & $0.935$ & $1.038$\\
\bottomrule
\end{tabular}
\caption{Sensitivity of wall traction and summed Reynolds-stress error $E_{\mathrm{sum}}=E_{xx}+E_{yy}+E_{zz}+E_{xy}$, with the errors from equation~(\ref{eq:profileerror}) in Appendix~\ref{app:statistics} expressed as fractions. The first row uses the constants of table~\ref{tab:closureparameters}.}\label{tab:relaxsensitivity}
\end{table}

The first row gives the smallest maximum wall-traction error across the two flows ($1.9\%$). Other settings reduce $E_{\mathrm{sum}}$ in Couette flow but underpredict its wall traction. The differences in channel traction are comparable to its standard error ($0.025$). A further channel test with $L_w^+=13.5$ and $C_{\mathrm{ref}}=0.025$ gave $\tau_w/\tau_{w,D}=1.029$ and $E_{\mathrm{sum}}=0.459$.

\subsection{Particle mass fractions and mean age}\label{app:popweights}
Consider a stationary population with continuous mass, fixed coefficients and no spatial redistribution. Of the mass fraction $\bar\alpha$ present at the start of a step, $q\bar\alpha$ survives, where $q=\exp(-\Delta t/\tau_{n,\mathrm{ref}})$ and $\tau_{n,\mathrm{ref}}=\Delta t+\mu_{\mathrm{ref}}/p_{\mathrm{ref}}$. The newly sampled mass fraction $\chi-\bar\alpha$ survives the entire step. Hence $\bar\alpha=q\bar\alpha+\chi-\bar\alpha$. Only the existing particles contribute explicitly to the particle flux, so their step-averaged fraction is $\bar\alpha_O=(\bar\alpha/\Delta t)\int_0^{\Delta t}e^{-t/\tau_{n,\mathrm{ref}}}\,\dd t$. These two relations give (\ref{eq:populationweights}).

\begin{samepage}
For a constant sampling rate and fixed $\tau_{n,b}$, the density of ages $a$ among surviving particles is proportional to $\Pr(L_b>a)$. The shifted exponential law (\ref{eq:times}) then gives
\begingroup
\begin{equation}
 T_R=\frac{\int_0^\infty a\Pr(L_b>a)\,\dd a}{\int_0^\infty\Pr(L_b>a)\,\dd a}
 =\frac{\mathbb E[L_b^2]}{2\mathbb E[L_b]}
 =\tau_{n,b}+\frac{\Delta t^2}{2(\Delta t+\tau_{n,b})}
 \approx 1.3\Delta t
 \label{eq:appendixshiftedage}
\end{equation}
\endgroup
for $\tau_{n,b}\approx1.1\Delta t$.
\end{samepage}

\subsection{Wave flux and the GKS limit}\label{app:wavecoeff}
For a Maxwellian $g$ with two internal degrees of freedom and gas constant $R=1$, define
\begingroup
\begin{equation}
 (\bm F,\bm D,\bm T)=\int u_n\bm\psi
 \big(g,\bm u\boldsymbol\cdot\nabla g,\partial_t g\big)\,\dd\Xi .
 \label{eq:appendixgksmoments}
\end{equation}
\endgroup
Here $u_n$ is the molecular velocity component along the face normal, $\bm\psi=(1,\bm u,(|\bm u|^2+|\bm\zeta|^2)/2)^{\mathsf T}$, $\dd\Xi=\dd\bm u\,\dd\bm\zeta$ and $\int\bm\psi(\partial_tg+\bm u\boldsymbol\cdot\nabla g)\,\dd\Xi=0$. The interface state is the mean of the two face states. The gradients use incident moments from the left for $u_n>0$ and from the right for $u_n<0$. Subscripts $W$ and $H$ refer to the total and wave states.

With $J_n$ from (\ref{eq:waveflux}), $J_{1n}=\int_0^\eta t e^{-t/\tau_n}\,\dd t$ and $q_1=\eta-J_n$, integration of the two wave contributions gives
\begingroup
\begin{equation}
 \begin{aligned}
 \gF^{\mathrm{eq}}&=q_1\bm F_W+J_{1n}\bm D_W+\tfrac12\eta^2\bm T_W
  -\tau_\mu q_1(\bm D_W+\bm T_W),\\
 \gF^{\mathrm{fr,wave}}&=J_n\bm F_H-J_{1n}\bm D_W
  -\tau_\mu J_n(\bm D_W+\bm T_W)+\gF^{\mathrm{int}} .
 \end{aligned}
 \label{eq:appendixwaveweights}
\end{equation}
\endgroup
For a face with unit normal $\bm n$, let $\bm b_p=(0,\bm n,\bm v_p\boldsymbol\cdot\bm n)^{\mathsf T}$. The stored energies of the existing particles give the cell moments
\[
 (\bm B,\bm C)=\frac{\gamma-1}{V}\sum_{p\in O}m_pe_p
 \big(\bm b_p,\bm b_p\otimes\bm v_p\big).
\]
The corresponding flux is $\gF^{\mathrm{int}}=J_n\{\bm B\}_f-J_{1n}\{\nabla\boldsymbol\cdot\bm C\}_f$, where braces denote the arithmetic mean of the adjacent cell values. The divergence is evaluated row by row with centred three-point differences. At a wall the interior values are used and the pressure work vanishes.

In (\ref{eq:appendixwaveweights}) the two $J_{1n}\bm D_W$ terms cancel and $q_1+J_n=\eta$, giving (\ref{eq:waveflux}) with
\begingroup
\begin{equation}
 \gF^{\mathrm{GKS}}=\eta\bm F_W+\tfrac12\eta^2\bm T_W
        -\tau_\mu\eta(\bm D_W+\bm T_W).
 \label{eq:appendixwavecancellation}
\end{equation}
\endgroup
Thus $\tau_\mu$ alone sets the molecular transport. With no particles, $\bm F_H=\bm F_W$ and $\gF^{\mathrm{int}}=0$, giving (\ref{eq:gkslimit}) for either integration interval.

\subsection{Reconstruction and two-stage update}\label{app:twostage}
For each reconstructed face state $\bm W_f$ of cell $i$, the corresponding wave state $\bm H_f$ is
\begingroup
\begin{equation}
 \bm H_f=\bm H_i+\vartheta_i
       \frac{\rho_{H,i}}{\rho_i}(\bm W_f-\bm W_i),
       \qquad 0\leq\vartheta_i\leq1.
 \label{eq:appendixbackgroundmap}
\end{equation}
\endgroup
The largest $\vartheta_i$ for which every wave face state has positive density and internal energy is used. The wave gradients are the total-field gradients multiplied by $\vartheta_i\rho_{H,i}/\rho_i$.

At each stage, let $\gF_{1/2}=\gF^{\mathrm{wave}}(\Delta t/2)$ and $\gF_1=\gF^{\mathrm{wave}}(\Delta t)$ in (\ref{eq:waveflux}). Integrating a linear approximation to the wave flux gives $\gF^{\mathrm{wave}}(\eta)=\eta\bm F+\tfrac12\eta^2\bm F_t$. Solving for the flux and its time derivative gives
\begin{equation}
 \bm F=\frac{4\gF_{1/2}-\gF_1}{\Delta t},\qquad
 \bm F_t=\frac{4(\gF_1-2\gF_{1/2})}{\Delta t^2}.
 \label{eq:appendixfluxfit}
\end{equation}
Denote the negative wave-flux divergence plus prescribed stage sources by $\mathcal L$ and the corresponding operator on $\bm F_t$ by $\mathcal L_t$. The update is
\begingroup
\begin{align}
 \bm W_i^*&=\bm W_i^n+\frac{\Delta t}{2}\mathcal L_i^n
       +\frac{\Delta t^2}{8}\mathcal L_{t,i}^n
       +\frac{\bm w_i^{\mathrm{fr,part}}(\Delta t/2)}{V_i},
 \label{eq:appendixhalfstep}\\
 \bm W_i^{n+1}&=\bm W_i^n+\Delta t\mathcal L_i^n
       +\frac{\Delta t^2}{6}
          (\mathcal L_{t,i}^n+2\mathcal L_{t,i}^*)
       +\frac{\bm w_i^{\mathrm{fr,part}}(\Delta t)}{V_i}.
 \label{eq:appendixfullstep}
\end{align}
\endgroup
The particle contributions at $\Delta t/2$ and $\Delta t$ are accumulated from $t^n$ along the same trajectories, including wall reflections. The full-step contribution includes that of the first half-step (\S\ref{sec:integration}).

\section{Statistical definitions}\label{app:statistics}
For the stress statistics, angle brackets denote an average over time and over planes parallel to the walls. With $\widetilde U_i=\langle\rho U_i\rangle/\langle\rho\rangle$, the resolved and particle contributions to the reconstructed stress are
\begingroup
\begin{equation}
 \begin{aligned}
 R_{ij}^{\mathrm{res}}&=\frac{\langle\rho U_iU_j\rangle}{\langle\rho\rangle}
                   -\widetilde U_i\widetilde U_j,\qquad
 R_{ij}^{\mathrm{rec}}=R_{ij}^{\mathrm{res}}+R_{ij}^{P},\\
 R_{ij}^{P}&=\frac{\langle\Pi_{ij}\rangle}{\langle\rho\rangle},\qquad
 \Pi_{ij}=\frac{1}{V}\sum_pm_p(v_{p,i}-U_i)(v_{p,j}-U_j).
 \end{aligned}
 \label{eq:appendixreconstructedstress}
\end{equation}
\endgroup
In $\Pi_{ij}$, $U_i$ is the instantaneous total velocity of the host cell. Both $\Pi_{ij}$ and the mass fraction $\alpha_p=\sum_pm_p/(V\rho)$ include all particles present at the sampling time, including those generated during the step.

In figure~\ref{fig:cellparticles}, each particle is shown with probability $m_p/m_{\mathrm{ref}}$, with $m_{\mathrm{ref}}=0.0048$ in both flows. The expected number of dots in any region is its total particle mass divided by $m_{\mathrm{ref}}$. The channel and Couette panels show $130$ of $15\,318$ and $167$ of $3825$ particles, respectively. Each panel has $36$ dots in W, with $15$ in C for the channel and $29$ for Couette flow.

The statistics for the two walls are computed separately before the profiles are folded. Normal stresses are even. Under reflection the shear changes sign in the channel and retains its sign in Couette flow, where velocities are measured relative to each wall with a common orientation towards the centreplane. The DNS stresses are the published incompressible Reynolds moments. For figure~\ref{fig:meanown} each calculation uses its own friction velocity, obtained from the signed mean wall tractions,
\begingroup
\begin{equation}
 C_f=\frac{|\langle\tau_{w,l}\rangle|+|\langle\tau_{w,u}\rangle|}
             {\rho_{\mathrm{ref}}U_{\mathrm{ref}}^2},\qquad
 u_{\tau,\mathrm{eq}}=U_{\mathrm{ref}}\sqrt{C_f/2}.
 \label{eq:appendixfriction}
\end{equation}
\endgroup

The WPTS runs start from developed turbulence on the same mesh without particles. The averaging intervals in units of $h/U_{\mathrm{ref}}$ are $100$--$300$ for the channel and $100$--$200$ for Couette flow. For each single realisation the standard error in table~\ref{tab:performance} is the standard deviation of ten consecutive equal-length block means divided by $\sqrt{10}$. For the momentum balance in \S\ref{sec:profiles}, the stored gradients of the running Favre velocity are averaged at intervals of $h/U_{\mathrm{ref}}$. The gradient follows from a quadratic interpolant through three neighbouring points, using the prescribed wall velocity and the first two cell-centre velocities at each wall. The resulting shear-stress errors use (\ref{eq:profileerror}).

Relative profile errors use unweighted sums over common half-domain layer centres $j$, with $q_j$ the computed value and $q_{D,j}$ the DNS value at the same location,
\begingroup
\begin{equation}
 {E_q=\left[\frac{\sum_j(q_j-q_{D,j})^2}{\sum_jq_{D,j}^2}\right]^{1/2}.}
 \label{eq:profileerror}
\end{equation}
\endgroup
For a wall-distance band, the fraction of the reconstructed stress carried by particles is $\sum_m R_{ij}^{P}(d_m)/\sum_m R_{ij}^{\mathrm{rec}}(d_m)$, with both sums over the layers $m$ in the band.

For WALE, $\widetilde\nu_t=\langle\mu_t\rangle/\langle\rho\rangle$. The modelled shear follows from the difference between the GKS momentum fluxes evaluated with and without eddy viscosity at the same face state. The flux difference is integrated in time with the GKS weights and then interpolated to the layer centres. The combined shear uses the scale $\rho_{\mathrm{ref}}u_{\tau,D}^2$.

\begingroup
\def\natexlab#1{#1\kern.12em}

\endgroup
\end{document}